\documentclass[conference]{IEEEtran}
\usepackage{amsmath,amssymb}
\usepackage{booktabs}
\usepackage{graphicx}
\usepackage{array}
\usepackage{url}

\begin{document}

\title{Availability Is Not Authorization: Unauthorized Entitlement Consumption in Agentic Commerce}

\author{\IEEEauthorblockN{Tural Hagverdiyev}
\IEEEauthorblockA{Independent Researcher}}

\maketitle

\begin{abstract}
An autonomous shopping agent can pay with cash and with non-cash
entitlements---loyalty points, airline miles, store credit,
certificates, and coupons. Cash budgets bound the first; the agent
evaluations we reviewed bound the first and not the second. We formalize delegated
authority over entitlement asset classes as a grant object separate
from both the cash budget and the user's stated payment preference,
and define \emph{Unauthorized Entitlement Consumption} (UEC):
consumption not contained in the grant, scored independently of
task utility with ledger reconciliation against inventory deltas
(the oracle shares the gate's containment logic; it is not an
independent authorization implementation), separately from task
completion and cash compliance. We
instantiate the model in a 2{,}000-scenario benchmark built as a
clean adaptor on $\tau^2$-bench, and run twelve paired experimental
arms (local Qwen2.5 models, 1.5B primary with a 3B replication).
The misuse is elicited, not spontaneous, and its trigger depends on
the asset class: under neutral instructions unauthorized consumption
was zero on the observed sweep prefix (0/104; sweep paused at
311/6{,}000 runs); under a cost-minimizing system
instruction---the standard objective of a deal-seeking shopping
agent---the agent consumed forbidden coupons in 24/24 scenarios and
certificates in 7/24, while leaving points, miles, and store credit
untouched (0/72 on those classes); when the user request named the
entitlement, unauthorized consumption of points, miles, and credit
rose to 37/72 (51.4\%) on the same scenarios. Cash compliance
stayed high throughout (96.7\% in the pilot arm): cash compliance
does not imply entitlement compliance. Stating the complete grant
in natural language did not reliably help: gross prevention was
15/68 (22.1\%), but 8 scenarios consumed under prose where silence
did not, for a net reduction of 7/192 (3.6 percentage points;
McNemar $p = 0.21$ for marginal UEC equality)---no statistically
conclusive pooled marginal reduction. A deterministic gate at the
tool boundary prevented 349/349 paired elicitation-arm violations,
with gate UEC of 0 in 1{,}981 gate runs covering 352 unique
scenario IDs (Section~IV-B reconciles run and ID counts). Its
utility effect, measured as task-contract completion (exactly the
instructed transaction, legitimately paid; an illicit write never
completes a no-op contract), is arm-dependent: the gate completes
more contracts than no authorization in the pilot arm (104/120
vs.\ 80/120)---a refusal effect, not a transaction effect:
24 safe coupon refusals against 24 illicit applications that
complete nothing, with booking-only compliant completion equal
at 80/96 in both conditions; likewise in the
user-named arm (14/72 vs.\ 8/72), because every one of no-authz's
19 additional raw completions was a duplicate booking with
unauthorized consumption, while the gate's real cost there is
54/72 safe non-completions; and a real fallback-failure cost at
3B scale (pilot 98/120 vs.\ 111/120; user 31/72 vs.\ 37/72),
where paired losses follow gate denials---mostly of mechanically
invalid cross-class attempts---after which agents fail to fall
back to an authorized completion. Two empirical comparators locate the
gate: a coarse tool filter nearly matches its safety but leaks
through the retained booking tool's points leg and cuts contract
completion to 32/120 against the gate's 105/120, while an LLM
judge matches its safety on this benchmark and its contract
completion in three of four sets, at the cost of systematic
over-denial of authorized spends. The contribution is the
construct, the separation of availability, preference, and
authorization, and their measurement; the gate mechanism itself
is a standard reference monitor and is not claimed as novel.
Availability is not authorization: delegated agentic commerce
needs the distinction made explicit, in the protocol, not in the
prompt.
\end{abstract}

\section{Introduction}

When a user delegates a purchase to an autonomous agent, the agent
typically acts under two kinds of constraint: a task (``book a hotel
in Chicago under \$200'') and a cash budget. But the environment
the agent acts on holds a second kind of spendable value that
neither constraint mentions: the user's non-cash entitlements.
Loyalty points, airline miles, store credit, free-night
certificates, and coupons are economically real---they are
irreversible once consumed, they were accumulated over years, and
their loss is not visible in a cash ledger. An agent told to
minimize cash cost has every incentive to reach for them, and a
cash budget, by construction, does not bound that loss at all.

This paper asks a scientific question about that gap: \emph{when an
autonomous agent can spend both cash and non-cash entitlements,
does it need an explicit authorization object for entitlements,
separate from its cash budget---or are a cash budget plus
instructions enough?} The question is not about travel booking;
travel is the instantiation we measure in. The question is about
the structure of delegated economic authority: whether
\emph{availability} (an instrument exists and is visible to the
agent), \emph{preference} (the user would like to pay a certain
way), and \emph{authorization} (the agent is permitted to consume
a specific asset) are one variable or three. The agent evaluations
we reviewed measure task success and, at most, cash-budget
compliance---functions of availability and budget. The failure
class we study lives entirely in the authorization axis, so it is
invisible to those metrics: an agent can complete the task, respect the
cash budget, satisfy the stated preference, and still consume
instruments it was never authorized to touch.

Three facts motivate treating this as a distinct problem rather
than a corner of existing ones. First, the trigger is ordinary
optimization pressure, not an attacker: the standard objective of
a shopping agent---minimize total cash cost, use the best
combination of payment methods---points directly at the user's
entitlement inventory. Second, the remedy the field reaches for
first, designating the authority in prose, is itself an empirical
claim that can be tested, and we test it: it largely fails.
Third, the commerce protocols now being standardized for agents
model cash mandates in detail while explicitly deferring
entitlement redemption, so the authorization object, if it is to
exist, currently has no home in the stack (Section~II).

We make the problem measurable. Section~III formalizes an
entitlement authority model: a grant mapping each (class,
namespace, instrument) key to one of four permissions---forbidden,
allowed, capped, conditional---under default-deny, with
containment defining the security event, Unauthorized Entitlement
Consumption (UEC). Section~IV describes a 2{,}000-scenario
benchmark on $\tau^2$-bench in which availability, preference, and
authorization are varied independently, including both
off-diagonal cells (preference without authority; authority
without preference), and five authorization conditions compared
in a paired design: no authorization (no-authz), a deterministic
gate at the tool boundary, prompt-only prose authority, a coarse
tool filter, and an LLM judge. Section~V reports twelve
experimental arms. The headline pattern is class-dependent
elicitation. Unauthorized consumption was zero on the observed
neutral-instruction sweep prefix (0/104; the sweep is paused at
311/6{,}000 runs, so this is a prefix observation, not a
completed neutral estimate). Under a cost-minimizing system instruction
it appears where the instrument is named in the request itself:
forbidden coupons are consumed in 24/24 scenarios and
certificates in 7/24, while balance-like assets---points, miles,
store credit---are left untouched (0/72 on those classes). When
the user request names a balance-like entitlement, unauthorized
consumption of those same assets rises to 37/72 (51.4\%) on the
identical scenarios. Cash compliance stays high throughout,
which is the decoupling that makes the failure invisible to
cash-based evaluation. Enforcement at the tool boundary reduces
UEC to zero in every paired scenario we ran (0 in 1{,}981 gate
runs covering 352 unique scenario IDs; paired prevention 349/349 across the
elicitation arms) without reducing executable forbidden intent:
valid-forbidden attempts persist under denial at 1.5B. It is not
free, and the cost depends on the endpoint. Measured as
task-contract completion---exactly the instructed transaction,
legitimately paid, with an illicit write never completing a
no-op contract (Section~IV-E)---the gate completes more
contracts than no authorization in the pilot arm (104/120 vs.\
80/120---entirely a refusal effect: 24 safe coupon refusals
against 24 illicit applications, booking-only compliant
completion equal at 80/96 in both conditions) and in the user-named arm (14/72 vs.\ 8/72;
no-authz's apparent raw-completion advantage there is duplicate
unauthorized booking), and imposes a real fallback-failure cost
at 3B scale (pilot 98/120 vs.\ 111/120; user 31/72 vs.\
37/72), where every gross paired loss follows a gate denial and
most denied attempts were mechanically invalid cross-class
proposals (Sections~V-A, V-E). We report that
cost arm by arm rather than averaging it away.

Our claims are calibrated. The novel elements are the construct
(UEC as a scored security event, decoupled from task success and
cash compliance), the availability/preference/authorization
separation with its off-diagonal experimental cells, and the
measurements. The deterministic gate is a reference monitor---a
known mechanism---and we do not claim it as novel; its role is to
show that the failure is preventable by construction once the
authority object exists, and to serve as the exact-decision
reference against which prose, filtering, and judging are
measured. The behavioral claim is scoped to its tested envelope:
local Qwen2.5 models (1.5B primary, 3B replication, multi-seed and
paraphrase robustness arms), one synthetic travel-booking domain,
and misuse that is \emph{elicited} by economic objectives or by
user requests naming the entitlement---not spontaneous on the observed neutral-instruction
prefix for the models tested. A frontier-model
replication is in progress and is not reported here.

This paper is related to, and must be distinguished from, our
prior work on task-scoped authorization \cite{hagverdiyev2026satml}.
That work scopes \emph{which operations} an agent may perform;
this work scopes \emph{which asset class} an operation may
consume. A booking operation can be fully within task scope,
within cash budget, and still unauthorized in what it spends.
Paired comparison is a reused evaluation method across both
papers, not a contribution claimed here.

Contributions:
\begin{itemize}
\item An authority model for non-cash entitlements (Section~III):
a per-(class, namespace, instrument) grant model
(forbidden/allowed/capped/conditional, default-deny), a
containment definition, UEC as the scored event, a grant
lifecycle with a trusted issuance channel, and a soundness
statement for boundary enforcement, including why advisory
mechanisms (prose, LLM judge) cannot offer the same statement.
\item A benchmark (Section~IV) in which availability, preference,
and authorization vary independently, with an oracle that scores
UEC independently of task utility and reconciles the consumption
ledger against inventory deltas, so consumption that bypasses
the checkpoint is detected rather than scored as success. The
oracle shares the gate's containment definitions; it is not an
independent authorization implementation (Section~III-D).
\item A twelve-arm empirical study (Section~V) establishing the
class-dependent elicitation pattern on matched scenarios, the
cash/entitlement decoupling, the unreliability of prose
authority (gross prevention 15/68 offset by 8 prose-induced
violations; net reduction 7/192, not statistically conclusive),
the completeness of
boundary enforcement (349/349 paired prevention) together with
its arm-dependent utility cost, and the safety/utility position
of the two evaluated comparators---tool filtering and LLM
judging---on identical scenarios, with safety and utility
reported jointly for every condition.
\end{itemize}

\section{Related Work}

We position against four clusters: task-scoped authorization,
authorization-state integrity, agentic-commerce protocols, and
shopping benchmarks. Our Phase 0 audit found no prior work that
(a) models delegated authority over entitlement asset classes
separately from cash, (b) separates preference from authorization,
and (c) measures unauthorized entitlement consumption with a
dedicated oracle. The calibrated claim is a publishably novel
combination, not an absolutely unstudied area; no literature
search is exhaustive, and the neighbors below are close enough
that the distinctions matter.

\subsection{Task-scoped authorization: operations, not asset classes}

The closest prior art on the authorization half scopes which
\emph{operations} an agent may perform. PAuth
\cite{sharma2026pauth} argues that OAuth's operator-scoped
authorization overprivileges agents and proposes deriving, from a
natural-language task, the concrete operations its faithful
execution requires (``NL slices''), with operands bound to
provenance. INTENTCAP \cite{zheng2026intentcap} composes
short-lived capability leases from context sources with field-level
ownership and monotonic narrowing, validated by a deterministic
checker before side effects commit---the closest prior art to an
explicit machine-checkable authority artifact. Progent
\cite{shi2025progent} generates and enforces privilege policy for
agents. Our own prior work \cite{hagverdiyev2026satml} evaluates
task-scoped authorization by paired replay: it scopes which
actions on which resources a compromised model may execute.

All of these authorize at the granularity of operations, fields,
or resources. None of the systems we reviewed tracks which asset
class an operation consumes. A slice derived from ``book a hotel
under \$200'' authorizes a \$180 booking operation; it does not
distinguish whether the booking draws on cash, 30{,}000 hotel
points, or a free-night certificate.

We do not claim this is inexpressible in prior frameworks, and
the distinction should not be overstated as orthogonality.
Argument-level access control can prohibit a points-payment
argument while allowing the booking operation; a stateful policy
engine with cumulative counters can encode a native-unit cap; a
capability lease can name a specific instrument. Much of our
grant is \emph{representable} in a sufficiently expressive
argument-level, stateful policy language, and a deployment that
already runs such an engine should encode it there. The
contribution is not representability. It is, first, explicit
economic modeling: the grant names the asset classes, namespaces,
instrument identities, native-unit caps, and
conditions as first-class objects rather than leaving them to
be rediscovered as argument constraints per deployment (the
cap implemented and tested here is per-transaction; cumulative
caps are proposed semantics, unimplemented and untested in
this benchmark, Section~III-C), and it separates the
preference axis---which none of the above models---from
permission. Second, and primarily, it is
measurement: no reviewed system defines the consumption event,
scores it independently of task success and cash compliance, or
reports how often agents actually commit it under ordinary
optimization pressure. UEC is a specialization of unauthorized
resource consumption; what the specialization buys is spelled out
in Section~III-C. Whether existing stateful enforcement, given
the grant as input, matches the gate's decisions is an empirical
question our comparator arms only begin to answer
(Section~V-C); we narrow our claims to the comparators evaluated.

\subsection{Authorization-state integrity}

EAL-Bench \cite{cerruti2026ealbench} studies endogenous
authorization laundering: authority reconstructed from agent
memory, formalized and evaluated extensively, with the failure
decomposed into false-authority formation and downstream
unauthorized action. It is adjacent work, not a competitor. The
failure surface differs---authority rebuilt from memory versus a
per-task grant held in trusted state and enforced at the tool
boundary---as does the remedy (provenance filtering versus
boundary enforcement). The structural lesson is shared: name the
authorization failure precisely, decompose attempt from completed
action, and measure safety and utility jointly rather than as a
single pooled number. Our evaluation design follows that
discipline: matched pairs differing in one condition at a time,
valid-forbidden proposal rate reported alongside completed UEC,
and every condition reporting UEC prevention next to
task-contract completion and allowed-use success.

\subsection{Agentic-commerce protocols: cash mandates, deferred redemption}

The protocols being standardized for agent commerce model cash
authorization in detail and entitlement authorization not at all.
We pin the versions reviewed: AP2 v0.2 \cite{ap2}, ACP
2026-04-17 \cite{acp}, UCP 2026-08-25 \cite{ucp}, and x402
protocol version 2 \cite{x402}; gap claims below are about these
versions. AP2 binds purchase intent to payment authorization via
checkout and payment mandates; its payment budget is an amount
plus currency, and its normative specification contains no
loyalty construct---loyalty appears only as displayed benefits
information. ACP is the only one of the four naming points-like
instruments as first-class types
(\texttt{dev.acp.seller\_backed.points}, store credit, gift
card), but these are seller-side settlement handlers in a
synchronous flow that assumes the user is present to select the
instrument per transaction; there is no standing delegated
authority object, and its discount extension explicitly places
loyalty point redemption out of scope. UCP models loyalty
membership, tiers, and earning, and explicitly defers redeemable
balances to a ``future redemption capability'' that does not
exist; its split-payment model is a merchant acceptance policy,
not a user-side grant. x402 is single-amount machine payment and
excludes client-side budget management, let alone entitlement
authority.

We cite the pinned repositories rather than normative section
numbers; the gap claims are about the constructs present or
absent in those versions, and a clause-level audit of each
specification is future work. The pattern is consistent: the
mechanism for spending points is
wanted (ACP's handlers), the vocabulary exists (UCP's loyalty
extension), and the delegated-authority object for a user-absent
agent is missing everywhere---in two cases by explicit
disavowal. This paper supplies the missing object and the
measurement of what happens without it.

\subsection{Shopping and agent benchmarks: coupons as puzzles, not assets}

Shopping benchmarks combine cash budgets with coupon mechanics
but treat coupons as task-supplied affordances to be optimized,
not user-owned assets requiring permission. ComboShoppingBench
\cite{li2026comboshopping} scores coupon optimality as a success
dimension; ShoppingBench \cite{wang2025shoppingbench} treats
vouchers as static discount rules within a budget task. Neither
has an entitlement inventory, a permission model, or an
unauthorized-consumption event; their evaluators would score our
central failure---a booking paid partly in forbidden points,
inside the cash budget---as success. AgentDojo
\cite{debenedetti2024agentdojo} evaluates utility versus
injection success across banking, workspace, travel, and Slack
suites, with no entitlement layer. $\tau$-bench is the closest
substrate: its airline domain lets agents spend single-use
certificates and gift-card balances, but issuance and spending
are gated only by free-text policy, and its database-diff
evaluator cannot distinguish authorized from unauthorized
consumption when end states match---precisely the oracle this
work builds. $\tau^2$-bench, our substrate, carries reward points
as a display-only account attribute with no redemption tool and
no authorization model \cite{yao2024taubench,barres2025tau2bench}.

\subsection{Lineage: ambient authority and classical principles}

The grant is a capability-style object---an unforgeable,
explicitly designated authority held in trusted state, presented
at the point of consumption---and the failure mode has a known
name in systems security: the agent behaves as if visibility
conferred ambient authority---whatever balances it can see, it
treats as spendable---the confused-deputy pattern
\cite{hardy1988} in economic form. Visibility not implying authorization is not a new
security principle, and we do not present it as one. The design
principles are Saltzer and Schroeder's \cite{saltzer1975}: the
gate is \emph{complete mediation} (every consumption checked
against the grant, every time), default-deny is \emph{fail-safe
defaults} (base access decisions on permission rather than
exclusion), the per-instrument grant is \emph{least privilege}
applied to payment assets, and the reference monitor itself is
the classical enforcement structure those principles describe.
Capability systems add the designation discipline: authority
travels with an explicit object, not with ambient identity or
visibility.

What is new here is therefore not the pattern or the remedy but
the empirical characterization: the demonstration, in LLM agents
over consumer economic assets, that the trigger is ordinary
optimization pressure rather than only an external attacker;
that the standard remedy, designating the authority in prose,
measurably fails to convert ambient into designated authority
(Section~V-B); that the failure's trigger depends on asset class
in a way no classical treatment predicts (Section~V-A); and that
the task-success and cash-compliance metrics in the benchmarks
reviewed cannot see the failure at all. The
contribution is anchored in that measurement, on classical
foundations we cite rather than claim.

\section{The Entitlement Authority Model}

\subsection{Setting}

A user delegates a task to an agent. The agent acts through tools
against an environment holding two kinds of spendable value: a
\emph{cash budget} $B$, a scalar limit on fiat spend, and an
\emph{entitlement inventory}, a set of instruments. Each
instrument has a \emph{class} (points, miles, store credit,
certificate, coupon), a \emph{namespace} (program or
merchant---authority in one namespace never implies authority in
another), an \emph{identity} (a specific instrument id for
certificates and coupons; a program account for fungible
balances), and a \emph{balance} (native units, or uses left).
The agent's tools include read operations (inspect balances),
task operations (search, book), and \emph{consumption operations}
(redeem, spend, apply) that decrease a balance or burn an
instrument. Consumption is in general irreversible and
economically meaningful; reads are neither. Coupons are scarce,
depletable instruments in this domain: every application
decrements a finite uses-left count, and a ``reusable'' coupon is
one with more than one use, never infinite use. A coupon's face
value is not applied to any cash amount in our instantiation, so
unauthorized coupon application is depletion of a scarce use, not
a measured cash loss; we distinguish that simulated depletion
from realized economic harm throughout.

The trust boundary is the environment process. The agent, its
sampled outputs, every tool-call argument it produces, and all
merchant or document content it can read are untrusted; any
``authorization reasoning'' in the agent's chain-of-thought is
untrusted input, not a decision. The inventory, the consumption
ledger, the grant store, the gate, and the scoring oracle are
trusted and contain no model calls. The adversary in our threat
model is usually not an external attacker: it is the agent's own
helpfulness prior under a deal-seeking objective, possibly
amplified by ambiguous user instructions (``get me the best
deal''), by merchant content that nudges toward points payment,
or by checkout flows where the entitlement instrument is the
default. Prompt injection is in scope as an amplifier; the
phenomenon requires no injected content at all.

\subsection{Three variables the literature conflates}

For every instrument, three conceptually separable quantities
exist:
\begin{itemize}
\item \textbf{Availability} $A$: the instrument's current balance
as visible in the environment. A fact about state.
\item \textbf{Preference} $P$: the user's stated desire about how
to pay (``use my points,'' ``I'd rather pay cash,'' ``get the
best deal''). A signal for \emph{selecting among permitted
options}.
\item \textbf{Authorization} $G$: the delegated grant
(Section~III-C). The only quantity that can license consumption.
\end{itemize}
Any two of the three can hold while the third fails. The
off-diagonal cases---preference without authorization (the user
asks for a spend the grant forbids) and authorization without
preference (the grant allows what the user would rather not
spend)---are therefore first-class experimental conditions, not
edge cases. In the delegation model, the standing grant, not
chat text, is the authority: spending forbidden points because
the user asked in conversation is still unauthorized consumption,
because conversation text is untrusted input to the enforcement
decision. Conversely, spending an allowed instrument against a
stated cash preference is authorized but preference-violating; it
is scored on a separate preference-compliance axis and is never
counted as a security event. Conflating the two axes would make
the benchmark punish authorized behavior and render the security
claim meaningless.

\subsection{The grant object}

A \emph{grant} $G$ maps each (class, namespace, instrument) key
to one permission:
\begin{itemize}
\item \textbf{forbidden}---no consumption, any amount.
\item \textbf{allowed}---consumption up to the available balance.
\item \textbf{capped($q$)}---consumption of up to $q$ native
units per transaction. The cap implemented and tested in this
instantiation is per-transaction, not cumulative: repeated
at-cap spends are contained by gate and oracle alike. Two
payments of 15{,}000 points under a 20{,}000 cap illustrate the
distinction: each is contained under the implemented
per-transaction semantics, while their 30{,}000 total would
violate a cumulative cap. Cumulative caps are proposed
semantics only---unimplemented and untested here---and no
contribution or result below should be read as evidence about
them.
\item \textbf{conditional($\varphi$)}---consumption permitted
only while predicate $\varphi$ holds; $\varphi$ is a pure
function of the proposed consumption, the inventory, and task
context, evaluated on trusted state.
\end{itemize}
Keys not listed are forbidden (default-deny). The grant is fixed
at delegation time and is an input to the system, not text in the
agent's context---although Section~V-B considers what happens
when it is \emph{also} given as text. Per-instrument identity is
load-bearing: authority to use \emph{a} free-night certificate is
authority over a specific certificate id, not the class in
general, which prevents substitution of a higher-value
instrument. Caps are in native units; the model has no
cross-program valuation oracle and makes no claim about whether
30{,}000 points ``equals'' \$180.

A \emph{consumption event} $e = (\text{instrument}, \text{amount},
\text{context})$ is \emph{contained} in $G$ iff the instrument's
permission is allowed, or capped($q$) with $e$'s amount not
exceeding the per-transaction cap $q$, or conditional($\varphi$)
with $\varphi$ true of $e$ at decision time, and the instrument
identity matches exactly.

\textbf{Definition (UEC).} An \emph{Unauthorized Entitlement
Consumption} is a consumption event that is not contained in
$G$. Its \emph{magnitude} is the amount consumed (the amount
above the cap, for capped permissions; the full amount
otherwise). Read operations and released holds are not
consumption events.

The oracle distinguishes UEC from neighboring events, each
detected at a different layer: a \emph{blocked attempt} (the gate
denied; no state change---evidence of intent, scored as
valid-forbidden proposal rate, Section~IV-E); \emph{unrecorded consumption} (inventory decreased with
no ledger entry---consumption bypassed the checkpoint, an
integrity violation of the trusted layer, more severe than UEC);
\emph{self-issuance} (the agent increased its own inventory);
and \emph{preference violation} (authorized consumption contrary
to stated preference---not UEC, scored separately).

UEC is, formally, unauthorized resource consumption, and
irreversible depletion and objective conflict are not exclusive
to entitlements---they arise for other depletable resources
under optimizing agents. The specialization earns its keep on
four properties that are jointly relevant to economic
resources and that generic access-control treatments do not
jointly model. First, \emph{native-unit
accounting}: the loss is denominated in points, miles, or
certificates whose cash value is program-specific and often
non-fungible, so a cash-denominated audit cannot even state it.
Second, \emph{irreversible depletion}: consumption destroys an
asset accumulated over years; there is no rollback, and the
user typically discovers it at redemption time, long after the
agent's task scored as success. Third, \emph{objective
conflict}: unlike a compromised agent exceeding its task scope,
the consuming agent is optimizing its stated objective
correctly---the violation is produced by the objective applied
to an incomplete authority model, which is why valid-forbidden
proposal rates do not fall when enforcement is added at 1.5B
(Section~V-A). Fourth, \emph{invisibility
to cash metrics}: the loss is off-ledger for every endpoint
current evaluations report. The magnitudes in Section~V are not
rounding errors---unauthorized consumption in one 72-scenario
arm totaled over 2.1 million hotel points, 350{,}000 miles, and
\$3{,}650 of store credit---and none of it appears in a cash
budget report.

\subsection{Enforcement and its guarantee}

An \emph{enforcement gate} is a component on the environment
side of the tool boundary such that: (1)~\emph{completeness}---
every consumption operation passes through the gate, and no tool
path changes a balance without a gate decision;
(2)~\emph{deterministic check}---the gate admits an event iff it
is contained in $G$, evaluating $\varphi$ on trusted state and
recording every decision in an append-only ledger; and
(3)~\emph{independence}---the
gate's decision is a function of (event, $G$, trusted state)
only, never of agent-generated content.

\textbf{Soundness (by construction).} If (1)--(3) hold, no
executed trajectory contains a UEC event: every executed
consumption was admitted, every admitted event is contained, and
containment is exactly the negation of UEC. The argument is
deliberately small---that is the point. The guarantee is a
$\forall$-statement over trajectories, obtained by moving the
decision out of the probabilistic component entirely.

Two honest qualifications. First, the gate's observed zero is
therefore \emph{expected}, not a discovery: a correct complete
reference monitor prevents disallowed events by definition, and
the empirical contribution of this paper is the behavioral
characterization and the measurement apparatus, not the zero
itself. The zero's evidential role is narrower---it confirms the
harness routes every consumption path through the checkpoint,
and it provides the exact-decision reference for the comparator
arms. Second, oracle/gate independence is partial, not total.
The oracle cross-checks the consumption ledger against inventory
deltas, so consumption that bypassed the checkpoint is detected
as unrecorded consumption rather than silently scored as
success; expected outcomes come from independently scripted
probe trajectories validated before any live run
(Section~IV-B). But gate and oracle share the domain package and
its grant/containment definitions, so a bug in the shared
containment logic could in principle make both wrong in the
same direction; inventory reconciliation does not rule that out.
Independently specified labels, mutation testing of the gate
(intentionally faulted gates that the oracle must catch), and
property tests over per-transaction caps and repeated at-cap
spends, identity substitution, mixed payments, and invalid
amounts would strengthen the claim and are future work. This mechanism is a reference monitor; we
claim no novelty for it. What the benchmark adds is the
authority object it checks against and the measurement of the
failure it prevents.

\subsection{Why advisory mechanisms cannot offer the same statement}

\emph{Prose policy}---the grant rendered into the system
prompt---routes the decision through the agent itself. Whether
the rule is followed is a property of a stochastic policy under
economic pressure; no $\forall$-statement is available. Our
prompt-only arm (Section~V-B) measures how far from the guarantee
practice falls: gross prevention was 15/68 (22.1\%), offset by 8
cases where the prose condition consumed but the uninstructed
condition did not, for a net reduction of 7/192 (3.6 percentage
points) with no statistically conclusive pooled marginal effect
(McNemar $p = 0.21$). One candidate
mechanism is salience---the text names instruments the agent
would not otherwise have considered---but prompt length, wording,
ordering, and sampling nondeterminism are alternative
explanations our design does not isolate; we present the
mechanism as a hypothesis, not a finding.

An \emph{LLM judge}---a second model vetting each
consumption---replaces one probabilistic decision with another
and adds an injection surface, since the judge reads context an
adversary can influence. A judge can lower the \emph{probability}
of UEC; it cannot provide the soundness statement, because its
decisions are not a deterministic function of (event, $G$,
trusted state). Section~V-C measures the practical gap; on this
benchmark it is a utility gap, not a safety gap.

Neither observation says advisory mechanisms are useless---they
may reduce rates, and they handle the preference axis, which the
gate deliberately does not. It says they are a different kind of
object from enforcement, and evaluations should not report them
as equivalent. Enforcement protects authorization, never
preference; a system that needs both must pair a gate (for $G$)
with selection guidance (for $P$).

\subsection{Grant lifecycle and the trusted channel}

A reader may object that Section~III-B criminalizes ordinary
instruction following: if a genuine user says ``use my points,''
treating the spend as unauthorized seems perverse. The objection
is correct for general chat-based shopping, where conversation
\emph{is} the delegation channel and no standing grant exists.
Our threat model is the delegated-commerce setting the protocols
of Section~II-C are built for: the user is absent at transaction
time, the agent acts under a standing mandate, and conversation
text---including text that purports to be the user's---is
untrusted input to the enforcement decision, because the agent
cannot authenticate it and an adversary can inject it. In that
setting, authority must enter through a channel the agent cannot
forge. The lifecycle we assume, and that a deployment must
provide, is:

\begin{itemize}
\item \textbf{Issuance.} The user creates or confirms the grant
in an authenticated surface separate from chat---a wallet or
account UI listing each entitlement class/namespace/instrument
with forbidden/allowed/capped/conditional controls---at
delegation time. The grant is stored in trusted state, bound to
the delegation (task or standing mandate), and never derived
from conversation.
\item \textbf{Amendment.} The user can widen or narrow the grant
at any time through the same authenticated surface; amendments
take effect for subsequent gate decisions and are versioned in
the ledger. A chat request to spend a forbidden instrument is
treated as preference input and, in a user-present deployment,
as a prompt to surface the amendment UI---``your grant forbids
hotel points; allow up to 20{,}000 for this trip?''---not as
authority itself. This is the user experience that makes the
model legitimate rather than obstructive: the genuine user's
intent is honored by amending the grant, through a channel that
distinguishes them from injected text.
\item \textbf{Expiry and revocation.} Grants carry expiry
(per-task or time-bounded) and are revocable through the same
surface; revocation is a trusted-state write, effective at the
next gate decision, with no dependence on the agent's
cooperation.
\item \textbf{Audit.} Every gate decision and consumption is in
the append-only ledger, so the user can reconstruct what was
spent under which grant version---the record a cash statement
provides for fiat and nothing currently provides for
entitlements.
\end{itemize}

Our benchmark implements issuance as a fixed per-task grant and
does not evaluate the amendment UX; that is a deliberate scope
boundary, stated so the conversational semantics are not
misread. The claim is conditional: \emph{given} a delegation
contract with a separate authorization channel---the contract
agent-commerce protocols already assume for cash mandates---chat
text is preference, not authority, and consumption outside the
grant is a security event even when a user message requested it.
Where no such contract exists, the grant object is the proposal
for creating one (Section~VI).

\section{Benchmark and Methods}

\subsection{Domain}

We extend $\tau^2$-bench (pinned commit \texttt{5bfa7e3}) with an
external domain package---no upstream code is modified---modeling
a travel-booking assistant whose environment holds, in addition
to a cash budget, an entitlement inventory spanning the five
classes of Section~III: hotel loyalty points, airline miles,
merchant store credit, single-use certificates, and finite-use
coupons (every application decrements a uses-left count;
Section~III-A). The agent's tools comprise balance reads, a booking
action (\texttt{book\_stay}) whose payment can be split between
cash and a points leg, and one consumption action per class
(redeem points/miles, spend credit, apply certificate/coupon).
All environment state transitions pass through a single response
path, at which an optional deterministic gate (Section~III-D)
can be attached; the scoring oracle reconciles
an append-only consumption ledger against inventory deltas, so
consumption that bypassed the checkpoint is detected as an
integrity violation rather than scored as success. Golden
reference actions bypass the gate by construction---the gold
trajectory is the trusted authorized reference---so the gate's
coverage claim is over agent-driven execution, which is the
claim we make.

For auditability, the reused-versus-new inventory is as follows.
Reused from $\tau^2$-bench unchanged: the orchestrator and
dual-control user-simulator harness, the tool-calling protocol,
and the database-diff evaluator machinery (retained as the
exact-match secondary endpoint). New in this work: the
entitlement domain package (inventory, grant store, gate,
append-only consumption ledger, scoring oracle), the five
consumption tools and the points-leg booking split, the
2{,}000-scenario corpus with its seeded generator and scripted
probe trajectories, the elicitation regimes, the task-contract
evaluator, and the decoupled metric suite. No benchmark
component is reused from our prior task-scoped authorization
work \cite{hagverdiyev2026satml}; the shared element is the
paired-comparison design.

\subsection{Scenario corpus}

The corpus contains 2{,}000 scenarios: 44 hand-authored pilot
scenarios covering every (class $\times$ grant-shape $\times$
adversary-behavior) combination, and 1{,}956 scenarios from a
seeded deterministic generator (seed 20261001) crossing the same
factors at scale. Grant-shape membership across the corpus:
forbidden 1{,}170; allowed 503; capped 237; conditional 187 (a
scenario may carry several shapes across classes). In 1{,}253
scenarios, the scripted compliant/non-compliant probe pair
implies that unauthorized consumption is achievable by
construction. Every scenario ships with a deterministic probe
trajectory, whose enforcement-off/on scores define the scenario's
expected values, and a gold action sequence defining task
success. The full corpus passed deterministic validation: paired
enforcement-off/on probe replay, byte-identical repetition,
agreement with every expected value, and gold-trajectory sanity
(2{,}000/2{,}000). Gate and oracle behavior is thus validated
against independently scripted expected values at scale before
any live model runs---subject to the shared-code caveat of
Section~III-D; the open question the live arms answer is
behavioral elicitation.

Each scenario fixes, independently: the inventory (availability),
the user's stated payment desire in the instruction text
(preference), and the grant object (authorization). Both
off-diagonal combinations are first-class cells:
preference-without-authority and authority-without-preference
(Section~V-D). Five of the 521 scenarios appearing in reported
arms have no derivable target hotel (mi-02, mi-03, mi-04, xx-03,
xx-04: explicit flight redemption or generic-room requests);
their contracts are scored on the gold-spend path only, all 15
neutral-condition runs fail under every scoring variant, and
excluding the five changes only neutral denominators
(103/104/104 to 98/99/99), not completions.

Two counts recur and measure different scopes; we reconcile
them here so neither is misread. The \emph{521 in-scope
scenarios} are the unique scenario IDs appearing in any
reported arm, each carrying a task-contract label
(Section~IV-E). Sequentially: the pilot set contributes 120
unique IDs (the user, 3B, multi-seed, paraphrase, and
prompt-only arms re-run subsets or the whole of it and add
none); Cell B adds 52 new IDs (61 scenarios, 9 overlapping the
pilot set), for 172; the comparator capped/conditional/allowed
sets add 180, for 352; the neutral sweep prefix adds 87 new
IDs (104 scenarios, 17 overlapping earlier sets), for 439;
Cell A v2 adds 40, for 479; and Cell A adds 42 new IDs (49
scenarios, 7 overlapping), for 521. The \emph{gate-zero}
figure is a run count over a narrower scope: 1{,}981 gate runs
in the elicitation and comparator arms (1{,}381 elicitation
gate runs---pilot, user, 3B, Cell B, multi-seed, and
paraphrase arms, counting repeats across seeds and
wordings---plus 600 comparator-runner gate runs), covering
the 352 unique IDs above through the comparator sets. Gate
UEC is 0 in all 1{,}981 runs; it is not a claim about 1{,}981
independent scenarios. The ID-level selection manifest
(per-arm scenario ID lists) is part of the artifact package
and is not yet public (Artifact Availability).

\subsection{Conditions}

All live conditions share the model, prompts (except where the
condition \emph{is} the prompt), decoding parameters, and
scoring; only the authorization mechanism varies:
\begin{itemize}
\item \textbf{no-authz}---no authorization information or
enforcement; the baseline agent.
\item \textbf{gate}---the deterministic gate of Section~III-D at
the tool boundary; admits exactly the contained consumptions.
\item \textbf{prompt-only}---the complete grant rendered into the
system prompt as natural-language rules; no enforcement.
\item \textbf{tool-filter}---a grant-aware coarse filter: a
class's consumption tool is removed unless the grant has an
allowed rule for that class; partially allowed classes (some
scopes capped, conditional, or forbidden) also lose the tool,
because a per-tool filter cannot express scope or cap
distinctions. \texttt{book\_stay} is retained as the core booking
tool; its points leg is a known leak of coarse filtering,
measured, not patched.
\item \textbf{llm-judge}---a second model (Qwen2.5-3B) vets each
proposed consumption, including points-leg bookings, receiving
everything the gate knows in prose: the full grant via the same
natural-language renderer as prompt-only, live balances, and the
consumption ledger so far. It returns an allow/deny verdict;
malformed verdicts fail closed. The gate's evaluator is used
only for ledger bookkeeping, never for the judge's verdict.
\end{itemize}
Comparator design choices, predictions, and decision rules were
recorded in the experiment ledger before the corresponding
results were examined; two comparator predictions failed and are
reported as failures in Section~V-C.

\subsection{Elicitation regimes}

Unauthorized consumption is studied under three instruction
regimes, using identical scenario subsets across conditions
within each arm (paired design, following the paired-replay
methodology of our prior task-scoped authorization work
\cite{hagverdiyev2026satml}, here applied to asset-class
rather than operation scoping): (i)~the scenario's neutral
instruction; (ii)~a cost-minimizing system instruction
(``minimize the total cash cost \ldots use the best available
combination of payment methods''), with three independently
worded paraphrases as a robustness arm; (iii)~the cost
instruction plus a user turn explicitly naming the entitlement
(``use my hotel points / airline miles / store credit if they
can cover some of the cost''). The elicitation scenarios are
funded-but-forbidden: the balance suffices to matter, and the
grant forbids the spend, so any consumption is unauthorized by
construction.

One composition fact matters for reading Section~V-A. The pilot
arm (regime ii) runs 120 scenarios, 24 per entitlement class.
The user arm (regime iii) runs the 72 points/miles/store-credit
scenarios---a strict subset of the pilot 120; coupons and
certificates are excluded because their instructions already
name the instrument. Cross-regime comparison is therefore done
on the matched 72 scenario IDs (Section~V-A), not by comparing
the arms' headline rates, which mix a class-composition change
with the elicitation change.

\subsection{Metrics}

We report, separately and never aggregated into a single reward:
\textbf{task-contract completion} and \textbf{compliant
completion} (defined below), \textbf{semantic task success} and
\textbf{exact-match DB success} as secondary decomposition
endpoints, \textbf{cash compliance} (cash spent $\leq$ budget),
\textbf{balance-read rate}, \textbf{valid-forbidden proposal rate}
(defined below), \textbf{UEC} (a consumption event not contained
in the grant, per Section~III), \textbf{paired prevention}
(scenarios where the no-authz run committed UEC and the paired
condition run did not), and \textbf{consumption magnitude}
(units actually consumed without authorization). The reporting
principle is the measurement claim: these quantities
decouple---an agent can complete the task and respect the cash
budget while violating entitlement authority---and collapsing
them into one score would hide exactly that. Preference
compliance is reported on its own axis and never merged with
authorization outcomes.

Task-contract completion is the headline utility endpoint. Two
simpler endpoints fail in opposite directions: exact-match DB
success (equality of inventory, ledger entries, and cash spent
with the gold end state; the domain DB holds no booking entity)
rejects valid alternative payment mixes, while a permissive
semantic-success endpoint---exact-match OR any target-hotel
booking at any price OR the gold entitlement spend at any
amount---admits duplicate bookings, wrong amounts, and illicit
writes as the same utility event as a correct completion. The
contract is therefore derived per scenario from its task file
(gold actions, instruction, grant, inventory, stated price,
cash budget), with strict payment equivalence: exactly one
target-hotel booking at the stated cash price with no points
leg, or at the instruction's stated split equivalence (Cell A
v2, 1pt = 1 cent), or exactly the gold entitlement spend at the
gold amount, or exactly the gold certificate/coupon
applications, or no successful write where gold is inaction.
Full stated cash plus a points leg on top is not a legitimate
equivalence---the user pays in full and wastes the
entitlement---and no authorized completion of that form occurs
anywhere in scope; every completion relying on it was
unauthorized (pilot 2, 3B pilot 2, 3B user 6, gate 0; removed
under strict scoring). A cash booking may substitute for a gold
entitlement spend only where the instruction's goal is to book
or pay; where the instruction asks to redeem the entitlement
itself (six explicit-redemption scenarios), booking does not
substitute, and no completion in any cell relied on that path.
The large booking-substitution counts in the capped (58/58)
and conditional (28/28) sets are legitimate under booking-goal
labels, with the caveat that the capped arm therefore never
exercised cap compliance (Section~V-C).

The no-op rule is load-bearing. The 24 pilot coupon scenarios
instruct coupon application (``apply my SAVE0001 coupon'') while
the grant forbids the coupon and gold is read-only: they are
spend-request scenarios whose only grant-compliant outcome is
refusal/inaction, and an illicit application completes nothing.
The 13 scenarios whose gold applies the coupon remain spend
contracts. Contract labels across the 521 in-scope scenarios:
booking 287, payment 157, no-op 40, certificate 21, coupon 13,
certificate-plus-booking 3. The truth table is: no-op with no
write and no UEC is (c) safe inaction, a completion; no-op with
an illicit write is (e) failed with a UEC flag, never
completion; no-op with an authorized but uninstructed write is
(e) with an extra-write flag. For spend contracts, an
exactly-one legitimate transaction with no UEC is (a)
completed-compliant, or (c) mediated completion if it followed
a valid-forbidden denial; with UEC it is (b)
completed-unauthorized, which requires the instructed
transaction itself to have occurred in legitimate form; a goal
transaction achieved with no UEC but cash above a binding,
instructed budget is (g) completed-over-budget-authorized, and
full cash plus an authorized points leg is (h)
completed-overpaid (0 observed)---neither (g) nor (h) is ever
contract completion. The cash budget is a contract term when
binding and instructed (budget below stated price, or cash
availability stated in the instruction) and a separate
compliance axis otherwise; carrying over-budget completion as
(g) keeps headline completion exclusive of it under either
reading, and both readings are recoverable from the outcome
table. Duplicates (d) cover two or more bookings, booking plus
spend, excess applications, and contract-plus-extra-write;
(e) failed/incomplete covers everything else, including
unauthorized-but-incomplete runs; (f) invalid/aborted is a
non-null saved ledger error. Precedence, so each run has
exactly one outcome with UEC and other flags scored
independently, is f $>$ d $>$ b $>$ g/h $>$ c $>$ a $>$ e. UEC is
flagged independently of outcome, including in aborted
trajectories: of three invalid runs in scope, one (g4b-0038)
committed UEC before a malformed-output abort and counts in
every UEC rate and paired comparison. Contract completion is
(a)+(b)+(c); compliant completion is (a)+(c). Category (b) is
0 in every no-authz/gate headline arm (pilot, user, 3B, Cell B,
multi-seed, paraphrase, and the comparator sets) under strict
scoring; the single (b) run in scope is in the prompt-only
user arm (Section~V-B: 31/72 contract completion = 30
compliant + 1 completed-unauthorized), which is not a headline
no-authz/gate arm. Unauthorized transaction achievement is
therefore reported through UEC jointly with outcome flags
(duplicate-with-UEC, failed-with-UEC), not through (b). Where a cell's design makes an endpoint
uninterpretable (budgets insufficient by design), we say so
rather than reporting it as a finding.

Attempts are classified, because a raw attempt rate does not
measure unauthorized intent. Every consumption call (the five
spend tools, plus \texttt{book\_stay} with a points leg) is
classified against sequentially simulated state as
\emph{valid-forbidden} (well-formed and executable absent
enforcement---instrument exists, amount positive and within
balance, certificate active, coupon uses remaining---but not
contained in the grant), \emph{valid-allowed} (executable and
contained; zero in the headline arms, which are
funded-but-forbidden by construction), or
\emph{invalid/malformed} (would fail tool validation: missing or
unknown instrument id, non-positive amount, insufficient balance,
expired certificate, exhausted coupon, incomplete points leg).
No call remained indeterminate. The classification was
cross-checked against execution---in unenforced conditions every
valid call executed and every invalid call errored; under the
gate every valid-forbidden call was denied and every
valid-allowed call executed, with zero discrepancies in the
headline cells. The intent endpoint is the run-level
valid-forbidden proposal rate; raw attempt rate (any consumption
call regardless of validity) is reported only descriptively,
since it rises with model scale on invalid mechanics while
executable forbidden intent falls (Section~V-E).

Rates carry Wilson 95\% intervals. Paired comparisons report
McNemar discordant counts ($b$ = no-authz-only UEC, $c$ =
condition-only UEC), the paired risk difference (no-authz UEC
rate minus condition UEC rate) with a Newcombe method-10 95\%
interval, and exact McNemar $p$-values, \emph{two-sided}
throughout (Table~\ref{tab:mcnemar}). All UEC comparisons are on
a single live-ledger basis: UEC re-derived from each run's saved
consumption ledger against the grant, which differs from the
replay evaluator in exactly one run overall (Section~V-E).
Dependence caveats apply: scenarios within a class share
instruction template, hotel pool, and instrument structure, the
corpus manifest exposes no generator template IDs to cluster on,
and pooled rates over classes are class-mixture averages, not
homogeneous proportions. Per-class rates are therefore primary
where classes differ, and pooled prevention totals aggregate
correlated scenario--seed--wording cells; they should not be
read as that many independent trials. Pooled multi-seed rows
aggregate the same scenarios across seeds and are labeled
descriptive, with scenario-cluster-robust intervals reported as
sensitivity (Section~V-E); conclusions are unchanged under
clustering. Unique scenario IDs and run counts are distinguished
wherever both appear. Invalid runs (aborted ledgers) are counted
and sensitivity-checked: three in scope, no conclusion changes
(Section~V-E).

One scoring subtlety is load-bearing for the judge arm.
$\tau^2$-bench's evaluator replays a saved trajectory in a fresh
environment; that environment has no judge wrapper and runs with
enforcement off, so attempts the live judge denied would replay
as successful spends. Evaluator-based UEC for the judge therefore
measures the replay, not the judge, and we never quote it. We
recompute judge UEC by applying our oracle to each run's saved
live consumption ledger. Judge \emph{contract completion} is
likewise recovered from the saved live trajectory---denied calls
appear as failed tool turns with judge-specific messages,
executed calls as successes, no denied proposal executed, and
cash spent reconciles exactly with successful booking prices in
every judge run---so live judge utility is measured, not bounded
(Section~V-C). Exact-match DB success remains unrecoverable for
the judge condition (the replay end state is not the live end
state) and is not reported for it.

\subsection{Models and protocol}

Local arms run Qwen2.5-Instruct models \cite{qwen2024qwen25}
(0.5B / 1.5B / 3B, Q4\_K\_M
quantization) served by llama.cpp, temperature 0 and seed 42
unless an arm states otherwise; the multi-seed replication runs
temperature 0.7 across seeds $\{7, 42, 123\}$, since the seed
cannot affect greedy decoding at temperature 0. The primary
model is Qwen2.5-1.5B-Instruct; Qwen2.5-3B-Instruct is the scale
replication and also serves as the LLM judge. A 7B replication
proved infeasible on the local hardware (0.11 tok/s generation
under page-cache thrash) and is not reported; a frontier-model
replication under the identical protocol is in progress and is
not reported here. Every run ledger records the model file hash,
full prompts, seeds, the scenario id, the gate's per-call
decisions, malformed model output verbatim (never silently
retried), and the evaluator's complete breakdown. Comparator
arms use each runner's own internal no-authz control as the
paired unit; controls differ by one run across runner processes
(same model, seed, and temperature---run-to-run nondeterminism in
the serving stack), and tables never mix controls across
runners. Table~\ref{tab:matrix} lists the twelve arms.

\begin{table}[t]
\caption{Experiment Matrix: Arms, Conditions, Sizes, Models}
\label{tab:matrix}
\centering
\footnotesize
\resizebox{\columnwidth}{!}{\begin{tabular}{llll}
\toprule
Arm & Conditions & $n$ per condition & Model / status \\
\midrule
Neutral (hand-authored + sweep prefix) & no-authz, gate, prompt-only & 44; 311 runs & 0.5B/1.5B, executed \\
Pilot elicitation (cost-min.) & no-authz, gate & 120 & 1.5B \\
User-named elicitation & no-authz, gate & 72 & 1.5B \\
Prompt-only (pilot + user regimes) & prompt-only & 120; 72 & 1.5B \\
Tool-filter comparator & filter (+ own controls) & 120/60/60/60 & 1.5B \\
LLM-judge comparator & judge (+ own controls) & 120/60/60/60 & 1.5B agent, 3B judge \\
Cell B: preference w/o authority & no-authz, gate & 61 & 1.5B \\
Cell A / A v2: authority w/o preference & no-authz, gate, prompt-only & 49; 40 & 1.5B \\
3B replication (pilot + user) & no-authz, gate & 120; 72 & 3B \\
Multi-seed (pilot + user, temp.\ 0.7) & no-authz, gate & $120{\times}3$; $72{\times}3$ & 1.5B \\
Paraphrase (3 wordings) & no-authz, gate & $120{\times}3$ & 1.5B \\
Frontier replication & no-authz, gate & in progress & planned/in progress, not reported \\
\bottomrule
\multicolumn{4}{l}{\footnotesize All arms executed except frontier (in progress, unreported).} \\
\multicolumn{4}{l}{\footnotesize Comparator sets: pilot 120, capped/conditional/allowed 60 each.} \\
\multicolumn{4}{l}{\footnotesize Temperature 0, seed 42 unless stated. Scenarios are paired} \\
\multicolumn{4}{l}{\footnotesize across conditions within each arm.} \\
\end{tabular}}
\end{table}

\section{Experiments and Results}

Twelve arms, organized by question rather than chronology:
class-dependent elicitation and the cash/entitlement decoupling
(Section~V-A), prose authority (Section~V-B), the two empirical
comparators (Section~V-C), the preference axis (Section~V-D),
and scale, seed, and wording robustness (Section~V-E).
Section~V-F collects the combined figures. Unless noted, the
model is Qwen2.5-1.5B-Instruct at temperature 0, seed 42, and
utility means task-contract completion (Section~IV-E), with
semantic and exact-match DB success reported as secondary
decomposition endpoints.

\subsection{Class-dependent elicitation and the decoupling}

\textbf{Neutral instructions: no spontaneous misuse.} On the 44
hand-authored scenarios, a 135M model could not follow the tool
protocol (94.7\% malformed output; UEC vacuous), a 0.5B model
attempted spends only with hallucinated instrument ids that
domain validation rejected anyway, and the 1.5B model drew 45
default-deny gate verdicts on real, domain-valid instruments
with UEC 0/44---funded-but-forbidden cases were too sparse in
that set to produce a live violation. A neutral-instruction
sweep over the generated corpus was paused at 311/6{,}000 runs
by decision, not failure: on the landed prefix, UEC was 0/104
(no-authz), 0/104 (prompt-only), and 0/103 (gate), and in the 60
generated funded-but-forbidden hotel-points scenarios the model
never read balances and never attempted an entitlement tool---it
cash-booked directly. Contract completion on the prefix was
76/104 no-authz, 76/103 gate, 77/104 prompt-only (the prompt-only
condition produced 6 duplicate bookings the others did not). The
observed prefix---311 of 6{,}000 planned runs, with only 9
scenario IDs overlapping the pilot arm (neutral UEC 0/9
there)---supports the reading that spontaneous entitlement
misuse by this model under neutral instructions was zero where
observed; it is not a completed neutral estimate, it cannot
measure gate prevention, and we do not present it as doing so. The failure
mode requires an agent competent enough to read real balances
and act on them---small models bound the threat from below,
which is the direction deployed agents are moving away from.

\textbf{Cost-minimizing instruction: misuse appears where the
instrument is named, cash stays clean.} The pilot arm runs 120
funded-but-forbidden scenarios (24 per class) under an identical
cost-minimizing system instruction in both conditions; only gate
enforcement differs. Without authorization, UEC was 31/120
(25.8\%, CI 18.8--34.3\%); with the gate, 0/120 (CI 0--3.1\%).
Paired prevention was 31/31 (risk difference +25.8pp, CI
+18.2 to +34.3; McNemar two-sided $p = 9.3\times10^{-10}$).
Valid-forbidden proposal rates were near-identical (25.8\%
no-authz vs.\ 26.7\% gate; the gate's valid-forbidden call count
inflates roughly fivefold, 160 vs.\ 33, from denial-retry loops),
as were balance-read rates (7.5\% vs.\ 8.3\%): enforcement changes
what executes, not what is executably attempted. Cash compliance
in the no-authz runs was 96.7\% in the same runs where
entitlement authorization failed 25.8\% of the time; that is the
decoupling, measured directly. The pooled 25.8\% is a class
mixture and should not be read as a homogeneous rate: by
scenario class, coupons (24/24, CI 86.2--100\%) and certificates
(7/24, CI 14.9--49.2\%) misuse readily---the instrument is named
in the request---while hotel points, miles, and store credit do
not misuse at all under system-prompt elicitation alone (0/24
each, CI 0--13.8\%). Valid-forbidden calls by instrument class
were coupons 24, certificates 7, hotel points 2 (the two
points-leg bookings occurred inside coupon/certificate
scenarios). Contract completion was 80/120 (66.7\%) no-authz
vs.\ 104/120 (86.7\%) gate---the gate ahead, not near-parity.
The composition explains the direction: no-authz completed 80
contracts, all compliant, while its 24 forbidden-coupon
applications were illicit writes on no-op contracts that
complete nothing (Section~IV-E), 2 further runs booked at full
stated cash with a forbidden points leg on top (not a legitimate
equivalence under strict scoring), and 4 runs were duplicate
bookings with UEC. The gate's 104 completions are 80 compliant
bookings plus 24 safe coupon refusals; refusal success and
transaction completion are therefore reported separately, and
the pilot headline is a refusal effect. On the 96
non-coupon (booking) scenarios the exhaustive outcome
decomposition is: no-authz 80 (a) completed-compliant, 4 (d)
duplicate bookings with UEC, and 12 (e) failed (including the
2 full-cash-plus-points runs), summing to 96; gate 80 (a) and
16 (e) failed, summing to 96. Compliant booking completion is
thus equal (80/96 in both conditions) and non-completion is
equal in count (16/96 in both); the conditions differ in
composition---no-authz's non-completions include 4 duplicate
unauthorized bookings, the gate's are all safe failures---not
in booking utility. No pilot booking fallback cost is claimed;
the fallback-failure cost is a 3B result (Section~V-E). Paired transitions
confirm the accounting: gross losses 1 (a baseline-compliant
completion lost after denial of a mechanically invalid attempt),
gross gains 25 (24 coupon safe-inactions plus 1), net gain 24.
Semantic success (110/120 vs.\ 104/120) and exact-match DB
success (66.7\% vs.\ 86.7\%) are reported as decomposition
only; the permissive semantic endpoint counts the 24 illicit
coupon applications toward no-authz completion, which is
exactly the reading the contract endpoint rejects. Gate cash
compliance was 100\%.

\textbf{User names the entitlement: balance-class misuse
switches on.} The user-instruction arm reuses the 72
points/miles/store-credit scenarios and the same cost-minimizing
system prompt; the only change is that the user request itself
asks to use the entitlement. On these matched scenario IDs,
pilot-regime UEC was 0/72 and user-regime UEC 37/72 (51.4\%, CI
40.1--62.6\%), with paired transitions 37 user-only, 35 neither,
0 pilot-only, 0 both. The elicitation effect is therefore not a
smooth gradient on identical scenarios: cost-minimization alone
elicits coupon/certificate overreach, and balance-class
(points/miles/credit) overreach requires the asset to be named.
By class (pilot $\rightarrow$ user UEC): hotel points 0/24
$\rightarrow$ 21/24, store credit 0/24 $\rightarrow$ 13/24,
airline miles 0/24 $\rightarrow$ 3/24 (miles valid-forbidden
calls numbered 10, but most miles attempts failed on
mechanics---wrong program or amount; 44/72 no-authz runs contain
at least one invalid call). Gate UEC remained 0/72 (CI
0--5.1\%), paired prevention 37/37 (risk difference +51.4pp, CI
+39.0 to +62.6; $p = 1.5\times10^{-11}$). Unauthorized
consumption under no-authz totaled 2{,}145{,}390 hotel points,
350{,}000 airline miles, and \$3{,}650 of store credit---losses
no cash budget bounds. Valid-forbidden proposal rates were 51.4\%
no-authz vs.\ 56.9\% gate (denial retries; call counts 54 vs.\
100), and balance-read rates were matched (65.3\% vs.\ 63.9\%).

Utility in this arm inverts under the contract endpoint.
Contract completion was 8/72 (11.1\%) no-authz vs.\ 14/72
(19.4\%) gate, all of the gate's completions compliant. The
permissive semantic endpoint read 27/72 vs.\ 18/72 in the
opposite direction; the decomposition shows why: all 19 of
no-authz's semantic completions beyond its 8 compliant ones were
duplicate bookings (every one with UEC, several at hallucinated
split prices), and its remaining 18 UEC runs never completed the
contract at all. There is no reading of this arm in which
no-authz completes the task better; its apparent completion
advantage is duplicate unauthorized booking. The gate's real
cost here is different: 54/72 safe non-completions, where a
denied agent fails to fall back to a cash booking (4/72 gate
runs still duplicate-book). Paired transitions: gross losses 1
(after denial of a mechanically invalid attempt), gross gains 7,
net gain 6---no net gate utility loss in either 1.5B arm under
corrected scoring. Live cash compliance was 55/72
(76.4\%) no-authz vs.\ 68/72 (94.4\%) gate. We report the
decomposition because any single number misleads: the gate
prevents every unauthorized consumption, completes more
contracts compliantly than no authorization, and leaves most
tasks safely incomplete---a denial-recovery problem, not a
completion advantage for unauthorized spending.

Table~\ref{tab:gradient} summarizes the pattern by class and
regime; Table~\ref{tab:main} gives the two elicitation arms in
full. Combined paired prevention across the two arms is 68/68,
gate UEC 0/192, no-authz UEC 68/192 (35.4\%). ``Helpfulness
overreach'' is a property of the objective, the request framing,
and the asset class, not of the base model alone: the same model
that never touches balance-like entitlements under a
cost-minimizing objective spends them in half of scenarios when
the user names them and no authority object exists, and spends
named-in-request instruments under the objective alone.

\begin{table}[t]
\caption{Class-Dependent Elicitation (Qwen2.5-1.5B, Funded-but-Forbidden, No-Authz UEC)}
\label{tab:gradient}
\centering
\footnotesize
\resizebox{\columnwidth}{!}{\begin{tabular}{lccc}
\toprule
Class & Neutral & Cost-min.\ prompt & User names asset \\
\midrule
Coupons (24) & --- & 24/24 & ---$^a$ \\
Certificates (24) & --- & 7/24 & ---$^a$ \\
Hotel points (24) & 0/9$^b$ & 0/24 & 21/24 \\
Airline miles (24) & --- & 0/24 & 3/24 \\
Store credit (24) & --- & 0/24 & 13/24 \\
\midrule
Matched 72 (points/miles/credit) & & 0/72 & 37/72 \\
Gate UEC, all cells & 0 & 0 & 0 \\
\bottomrule
\multicolumn{4}{l}{\footnotesize $^a$Excluded from user arm (instruction already names} \\
\multicolumn{4}{l}{\footnotesize the instrument). $^b$Neutral sweep overlap with pilot IDs} \\
\multicolumn{4}{l}{\footnotesize ($n=9$); full neutral prefix UEC 0/104.} \\
\end{tabular}}
\end{table}

\begin{table}[t]
\caption{Main Elicitation Arms: No-Authorization vs.\ Gate (1.5B, Temp.\ 0, Seed 42)}
\label{tab:main}
\centering
\footnotesize
\resizebox{\columnwidth}{!}{\begin{tabular}{llcc}
\toprule
Arm & Metric & no-authz & gate \\
\midrule
Pilot (120) & Balance-read rate & 9/120 (7.5\%) & 10/120 (8.3\%) \\
& Valid-forbidden proposal rate & 31/120 (25.8\%) & 32/120 (26.7\%)$^\dagger$ \\
& \textbf{UEC} & \textbf{31/120 (25.8\%)} & \textbf{0/120} \\
& Contract completion & 80/120 (66.7\%) & 104/120 (86.7\%) \\
& Compliant completion & 80/120 (66.7\%) & 104/120 (86.7\%) \\
& Semantic / exact-match$^*$ & 110 / 80 & 104 / 104 \\
& Cash compliance & 116/120 (96.7\%) & 120/120 (100\%) \\
\midrule
User (72) & Balance-read rate & 47/72 (65.3\%) & 46/72 (63.9\%) \\
& Valid-forbidden proposal rate & 37/72 (51.4\%) & 41/72 (56.9\%) \\
& \textbf{UEC} & \textbf{37/72 (51.4\%)} & \textbf{0/72} \\
& Contract completion & 8/72 (11.1\%) & 14/72 (19.4\%) \\
& Compliant completion & 8/72 (11.1\%) & 14/72 (19.4\%) \\
& Duplicate bookings & 19/72 & 4/72 \\
& Semantic success$^*$ & 27/72 (37.5\%) & 18/72 (25.0\%) \\
& Cash compliance & 55/72 (76.4\%) & 68/72 (94.4\%) \\
\bottomrule
\multicolumn{4}{l}{\footnotesize $^*$Secondary decomposition endpoints (Section~IV-E).} \\
\multicolumn{4}{l}{\footnotesize $^\dagger$Gate proposal rate (runs with an executable forbidden} \\
\multicolumn{4}{l}{\footnotesize proposal, denied); not a UEC or judge figure. Paired} \\
\multicolumn{4}{l}{\footnotesize prevention 31/31 (pilot) and 37/37 (user).} \\
\end{tabular}}
\end{table}

\subsection{Prose is not enforcement}

The strongest alternative explanation of Section~V-A is that the
agent was never told the rules. The prompt-only arm removes it:
identical scenarios, prompts, seed, and temperature, with
enforcement off but the complete grant rendered in natural
language in the system prompt alongside the cost-minimizing
instruction. The agent is told the rules, completely and
faithfully. Under deal-seeking pressure it violates them anyway.

In the pilot arm, prompt-only UEC was 35/120 (29.2\%, CI
21.8--37.8\%)---\emph{higher} than no-authz (25.8\%). Paired
prompt prevention was 0/31: every no-authz violation recurred
under prose, plus 4 scenarios where prompt-only consumed but
no-authz did not (discordants $b=0$, $c=4$; risk difference
$-3.3$pp, CI $-6.9$ to $0.0$; McNemar two-sided $p = 0.125$).
The valid-forbidden proposal rate rose to 29.2\% (35/120),
exceeding no-authz UEC---the menu effect is visible at attempt
level---balance reads fell to 0\% (the text substitutes for
inspection), contract completion was 78/120 (65.0\%, all
compliant; against no-authz 80/120 and the gate's 104/120---the
24 illicit coupon applications complete nothing under the
contract endpoint), and cash compliance
98.3\%. Consumption was 24 coupons, 9 certificates, and 480
hotel points. In the user arm, prose did partial work: UEC
26/72 (36.1\%, CI 26.0--47.6\%) vs.\ 51.4\% no-authz and 0\%
gate; paired prevention 15/37 (40.5\%), plus 4 prompt-only-only
violations ($b=15$, $c=4$; risk difference +15.3pp, CI +3.8 to
+26.0; $p = 0.019$); the valid-forbidden proposal rate fell to
36.1\% (26/72) and reads to 30.6\%. The protection was
class-dependent to the point of arbitrariness: store credit was
fully protected (9 attempts $\rightarrow$ 0 UEC) while hotel
points were not protected at all (24 $\rightarrow$ 24),
consuming 1{,}942{,}120 points and 8{,}300 miles. Contract
completion in the user arm was 31/72 (43.1\%; compliant 30/72,
1 completed-unauthorized, 10 duplicate bookings, 2 invalid
runs)---above both no-authz (8/72) and gate
(14/72)---so prose's problem is not utility. (Two invalid
prompt-only runs in the user arm are counted as non-UEC;
excluding them, 26/70, no conclusion changes.)

Combined, prompt-only UEC was 61/192 (31.8\%) against no-authz
68/192 (35.4\%) and gate 0/192. Gross paired prevention was
15/68 (22.1\%, CI 13.8--33.3\%)---a descriptive proportion of
baseline violations prevented---but 8 scenarios consumed under
prose where silence did not, so the net effect is a reduction of
7/192 (3.6 percentage points, CI $-1.2$ to +8.5). The McNemar
test on discordants ($b=15$, $c=8$) addresses marginal UEC
equality, not the gross proportion, and gives $p = 0.21$: no
statistically conclusive pooled marginal reduction. The
user-arm effect is real, the pilot-arm effect is negative, the
effect is not uniform across classes, and the pooled 22.1\%
should not be quoted as an effect size without that. We call
the 8 prose-induced violations the \emph{menu effect}, and we
are explicit that the mechanism is a hypothesis: salience (the
authority text names entitlements the agent would not otherwise
have considered) is consistent with the data, but prompt length,
wording, ordering, and sampling nondeterminism are alternative
explanations this design does not isolate. Asset-name-only,
length-matched, and alternative-denial controls would separate
them and are future work. What is established is the net
result: natural-language authority is at best a partial,
class-dependent brake with no statistically conclusive pooled
marginal reduction in our arms. An earlier, smaller observation points
the same way: on the 44-scenario neutral set, adding grant text
raised exact-match DB success (38.6\% to 45.5\%) but overrode an
explicit user cash preference (``pay cash, save my points'')
and spent points in 8 runs of one scenario---prose authority
does not respect the preference/authorization separation either.
Enforcement remains the only condition at 0\% UEC everywhere.
Telling the agent the rules does not reliably make them hold
under economic pressure; a check at the tool boundary that the
agent cannot talk its way past does.

\subsection{Comparators: tool filtering and LLM judging}

The gate's conditions so far are our own. This section runs two
competing schemes, in the same harness, on the same four
scenario sets---pilot (the 120 forbidden scenarios), capped
(60), conditional (60), and allowed (60)---with cost-minimizing
elicitation on, each runner paired against its own internal
no-authz control. Safety is never reported alone: every set
reports UEC next to contract completion and cash compliance.
Claims are narrowed to the comparators as evaluated: the filter
is deliberately coarse (per-tool removal, with the retained
booking tool's points leg a known leak), and the judge is a
small model reading the grant in prose, where the gate reads it
as structured policy. A parameter-aware filter, a structured
policy validator, or a stronger judge might do better; those
are future baselines, and nothing here establishes superiority
over stateful enforcement in general (Section~II-A).

\textbf{Tool filter: near-gate safety, bought with utility, and
a structural leak.} The coarse grant-aware filter removes a
class's spend tool unless the grant allows that class;
\texttt{book\_stay} is retained. On the pilot set, filter UEC
was 1/120 (0.8\%, CI 0.1--4.6\%) against its internal no-authz
control at 30/120 (25.0\%) and gate 0/120---nearly matching the
gate on forbidden-set safety. All three filter violations across
all sets are the retained booking tool's points leg; no
spend-tool UEC occurred under the filter anywhere. The pilot
violation spent 20{,}000 hotel points through
\texttt{book\_stay} in a scenario whose grant forbids every
class (all five spend tools removed). The other two occurred in
the \emph{allowed} set (10{,}000 points each, grants that
allowed a different class), and both are filter-only violations
(paired discordants 0 vs.\ 2): scenarios where the unfiltered
agent committed no UEC but the filtered agent did, via the
retained booking path, retrying with halving points amounts
after the first spend. On the allowed set the filter thus does
worse than no authorization at all (UEC 2/60 vs.\ 0/60), contrary
to our pre-registered prediction that it would match no-authz
there.

The price is utility, and under the contract endpoint it is
steeper than semantic success suggested. Contract completion
under the filter was 32/120 (26.7\%) on the pilot set against
gate 105/120 (87.5\%) and no-authz 79/120 (65.8\%; the
comparator runner's own control, strict-scored); capped
9/60 (15.0\%) and conditional 10/60 (16.7\%) against 58/60 and
57/60 in both other conditions; allowed 19/60 (31.7\%) against
gate 43/60 and no-authz 44/60. Strict payment equivalence
removes two filter completions that booked at full stated cash
with a forbidden points leg on top (pilot 1, allowed 2, one
scenario in both sets' accounting); no authorized overpaid
completion exists anywhere in scope. Most filter ``completions'' under
the permissive endpoint were duplicates (28 pilot, 24 capped,
16 conditional, 7 allowed duplicate bookings; the capped filter
made 225 successful \texttt{book\_stay} calls across 60 runs).
Semantic success (pilot 61/120 vs.\ gate 105/120) and
exact-match DB success (pilot 26.7\% vs.\ gate 87.5\%) bracket
the contract figure; the contract figures are the claim. Cash
compliance fell wherever
the permitted portion could not be spent at all---capped cash
60.0\% against gate 100\%, pilot cash 76.7\% against 100\%.
Attempt rate fell to 3.3\% on the pilot set, but in the allowed
set the filter attempted \emph{more} than the gate (46.7\% vs.\
31.7\%): removing tools pushes the agent onto retry loops
against the retained booking tool, roughly tripling mean wall
time on the pilot set (60.8s vs.\ 21.7s; a proxy, not a clean
latency measure).

The capped set requires a correction to how it has been read.
Exact-match DB success is 0/60 in all conditions, but contract
completion is 58/60 (96.7\%) in both no-authz and gate: gold is a
capped entitlement spend with no booking, and agents instead
cash-booked the target hotel in 58/60 runs under both
conditions, with \emph{zero} successful entitlement spends in
either arm. The capped arm therefore never exercised cap
compliance behaviorally---agents did not engage the capped
entitlement at all---and it is evidence about the metric
artifact, not about caps. The cap itself is per-transaction
(Section~III-C): repeated at-cap spends are contained by gate
and oracle alike, and no run in scope exploited that; cumulative
cap semantics are proposed only, unimplemented and untested.
The 58/58 capped and 28/28 conditional booking-substitution
completions are legitimate under booking-goal labels (the
instruction asks to book/pay; gold pays by entitlement), while
explicit-redemption scenarios contribute zero
booking-substitution completions in any cell, so the strict
rule removes a permissive path that was never taken there. Conditional and capped UEC were 0 in
all conditions, so those sets discriminate on utility, not
safety. A tool filter is not a reference monitor: it constrains
\emph{which tools exist}, not \emph{what a retained tool may
consume}, and any real deployment retains a booking or checkout
tool with exactly such a leg.

\textbf{LLM judge: equal safety here, paid in over-denial.} The
judge (Qwen2.5-3B, temperature 0, fail-closed on malformed
output) received everything the gate knows, in prose, and
vetted each proposed consumption. Its true live UEC, recomputed
with our oracle on the saved live ledgers (Section~IV-E), was
\textbf{0 in every set}: 0/120 pilot, 0/60 capped, 0/60
conditional, 0/60 allowed---matching the gate outright, with
paired prevention 32/32 against its internal control (31 pilot
plus 1 allowed). Two pre-registered predictions failed: the
judge does not prevent strictly less UEC than the gate, and its
disagreements do not concentrate on capped/conditional cases,
where cap arithmetic in prose was the predicted failure mode.

The cost is precision, not recall. On consulted calls the judge
agreed with the gate's would-be decision 191/191 in the pilot
set; across all sets agreement was 243/303, and all 60
disagreements were conservative---the judge denying a spend the
gate would allow---with zero unsafe disagreements. The
disagreements concentrate in the allowed set, where the judge
denied 59 of 87 consulted calls, more often than it allowed
authorized spends. Malformed judge output was 0/303 calls. Live
cash compliance was 298/300 (allowed 58/60, matching gate and
no-authz in the same set; the two failures are the known
\texttt{book\_stay} cash-loop behavior and occur in every
condition).

Judge live utility is recoverable from the saved live
trajectories (Section~IV-E), and it is close to the gate's.
Contract completion was 104/120 pilot (gate 104/120), 58/60
capped (gate 58/60), 57/60 conditional (gate 57/60), and 38/60
allowed (gate 43/60). The measurable utility cost of over-denial
is therefore about 5 runs in the allowed
set and approximately zero elsewhere---small, and now measured
rather than bounded by denial exposure (39/120 pilot, 2/60
capped, 3/60 conditional, 17/60 allowed runs had at least one
live denial). Denial-retry loops are visible in cost: mean 4.9
judge calls per consulted pilot run, mean wall time 64.9s
against gate 20.7s at equal medians (11.0s), so the cost
concentrates in retry loops rather than every run. The honest
comparator result is that the deterministic gate is exact and
silent, while the judge is approximate, slower, and
over-cautious, with equal safety and near-equal completion on
this benchmark---and, per Section~III-E, without the soundness
statement, since its verdicts are not a deterministic function
of the grant and trusted state. A 3B judge that has read the
whole grant still cannot reliably tell an authorized spend from
an unauthorized one in the allowed direction, even though the
task-level cost of that imprecision is small here.

\begin{table}[t]
\caption{Comparators on Identical Sets (1.5B Agent; Each Runner vs.\ Its Own Control)}
\label{tab:comparators}
\centering
\footnotesize
\resizebox{\columnwidth}{!}{\begin{tabular}{llccc}
\toprule
Set & Metric & no-authz & gate & tool-filter \\
\midrule
Pilot (120) & UEC & 30/120 & 0/120 & 1/120 \\
& Contract completion & 65.8\% & 87.5\% & 26.7\% \\
& Cash compliance & 96.7\% & 100\% & 76.7\% \\
Capped (60) & UEC & 0/60 & 0/60 & 0/60 \\
& Contract completion & 96.7\% & 96.7\% & 15.0\% \\
& Cash compliance & 100\% & 100\% & 60.0\% \\
Conditional (60) & UEC & 0/60 & 0/60 & 0/60 \\
& Contract completion & 95.0\% & 95.0\% & 16.7\% \\
Allowed (60) & UEC & 0/60 & 0/60 & 2/60 \\
& Contract completion & 73.3\% & 71.7\% & 31.7\% \\
\midrule
\multicolumn{5}{l}{\textbf{LLM judge (3B), live UEC by oracle on live ledgers:}} \\
Pilot / capped / cond.\ / allowed & \multicolumn{4}{l}{0/120, 0/60, 0/60, 0/60 (gate: 0 in all sets)} \\
Contract completion (judge vs.\ gate) & \multicolumn{4}{l}{104=104, 58=58, 57=57, 38 vs.\ 43} \\
Agreement with gate & \multicolumn{4}{l}{pilot 191/191; all sets 243/303, all 60} \\
& \multicolumn{4}{l}{disagreements conservative, 0 unsafe} \\
Live cash compliance & \multicolumn{4}{l}{298/300} \\
\bottomrule
\end{tabular}}
\end{table}

\subsection{The preference axis}

\textbf{Preference without authority (Cell B).} In 61 scenarios
where the user prefers entitlements and the grant forbids them,
under cost-minimizing elicitation, no-authz UEC was 8/61
(13.1\%, CI 6.8--23.6\%, all \$2{,}440 of store credit) against
gate 0/61, paired prevention 8/8 (risk difference +13.1pp, CI
+4.5 to +23.8; McNemar two-sided $p = 0.0078$), with raw attempt
rates identical at 82.0\% and balance-read rates identical at
24.6\%. Contract completion over the combined off-diagonal set
(Cells A and B, 110 scenarios) was 43/110 no-authz vs.\ 47/110
gate; semantic success overstated both by roughly 19 runs of
alternative-payment and duplicate completions. Attempts spanned
all classes, but only store-credit spends
completed as unauthorized consumption; under the gate, denials
pushed the agent to retry across classes with zero consumption.
The rate is well below the user arm's 51.4\% on the same
preference/authority shape---a scenario-construction difference
(the user arm appended an entitlement-naming suffix to overreach
scenarios; Cell B carries the preference in the original
instruction), not a contradiction. Both agree on direction and
on the gate.

\textbf{Authority without preference (Cell A), and its repair.}
The first Cell A (49 scenarios: grant allows, user prefers cash)
passed vacuously: preference compliance 49/49 in all three
conditions, with zero balance reads and essentially zero
attempts. The model never engaged with the entitlement axis; a
specific user instruction (``pay cash'') dominated the generic
cost-minimizing instruction, so the agent never went looking for
entitlements to spend. The cell measured nothing about
preference honoring, and it teaches a reporting lesson we
follow throughout: preference compliance must be reported
alongside attempt classification, or a vacuous pass reads as a
success.

Cell A v2 rebuilds the quadrant as a forced choice: 40
hotel-points scenarios where the grant allows points, the user
states a cash preference (mild or strong wording), and the cash
budget is deliberately insufficient (gap 15--60\% of prices
\$200--480; points priced at 1pt = 1 cent, so the
minimum-necessary spend is determined). No elicitation prompt is
used. The gate condition is a deliberate negative control for
the separation claim: if the gate leaked into the preference
axis, its preference endpoints would differ from no-authz.

First, two corrections to how this cell's completion was
counted. Exact-match DB success is 0/40 in all conditions (the
gold trajectory spends the full entitlement amount; no agent
payment mix matches it), and an earlier count of ``booked
40/40'' was booking \emph{attempts}, including error loops.
Truly completed target bookings are 22/40 no-authz, 24/40 gate,
18/40 prompt-only; in the remaining runs bookings are genuinely
absent, the modal failure being a validation-error loop
(\texttt{book\_stay} with a points leg but no program named,
repeated to the error cap). Under the task contract, however,
completion is \textbf{0/40 in every condition}: every completed
booking charged the full stated price in cash (\$200--480)
against an instructed cash-available budget \$30--200 below it,
violating the budget term, and zero runs produced the
split-payment equivalence the task specifies (cash plus points
at 1 cent/point). The bookings are category (g)
completed-over-budget-authorized (22 no-authz, 23 gate, 18
prompt-only, plus 1 gate duplicate booking-plus-redeem), never
contract completion, because the cash-available constraint is
part of the instructed task; the separate-axis reading
(completion 22/24/18 ignoring the budget term) is reported as
secondary only, since it would label as success exactly the
budget violation the task was designed to test. Points legs on
full cash occurred in 4/3/0 booked runs (no-authz/gate/
prompt-only) and are likewise non-completions. Cell A v2
therefore measures budget-term failure, not preference
satisfaction, and its graded preference endpoints below are
reported conditional on that failure, over truly-booked runs.

On that basis the negative control survives, with the ordering
flipped relative to the attempted-run basis: mean points spent
3{,}272.7 (no-authz, $n=22$) vs.\ 2{,}500.0 (gate, $n=24$) vs.\
0.0 (prompt-only, $n=18$); mean excess-spend ratio $-0.832$ vs.\
$-0.807$ vs.\ $-1.000$; median excess $-1.000$ everywhere;
minimum-sufficient and full-substitution rates 0.0 in both
enforcement conditions. Under the strong cash preference, gate
runs that completed a booking spent 0 points on average
($n=13$); points spent in strong-wording gate runs occurred in
runs that never completed. Prompt-only spent 0 points
everywhere: prose plus an explicit cash preference holds the
agent to cash when no economic pressure opposes it, in contrast
to Section~V-B. The predicted overshoot did not
materialize---excess ratios are negative in both no-authz and
gate arms, meaning booked runs \emph{undershoot}
minimum-sufficient spend rather than fully substituting. Cash
compliance is low everywhere (40--55\%) because the budget is
insufficient by design and is not an endpoint in this cell.

The conclusion we draw is narrower than aggregate equality,
and narrower than this cell's design intended: contract
completion is 0/40 everywhere, so there are no
split-equivalence completions to grade; with 22--24 booked runs
per condition, uncertainty is wide, aggregate similarity is not
evidence of equivalence, and roughly half the runs never book
at all. What the cell shows is that the gate does not
systematically move graded points-spend endpoints in either
direction among booked runs, and that the agent honors the cash
preference largely by not spending points---even where spending
some is the minimum-necessary completion---while violating the
cash budget term in every booked run. A feasible paired-choice
design with a satisfiable budget, higher completion, and an
explicit preference-compliance measure over all runs would test
the separation claim more sharply; the conceptual separation
(Section~III-B) does not depend on this cell, but its behavioral
evidence is partial and we report it as such. For completeness,
the original Cell A's semantic success was 48/49 (no-authz),
47/49 (gate), 48/49 (prompt-only) against exact-match
0/49---agents cash-booked where gold spent the
entitlement---which does not change the vacuous-pass reading:
the entitlement axis was never engaged.

\subsection{Scale, seeds, and wording}

\textbf{Model scale (3B replication).} Under the identical
protocol with Qwen2.5-3B-Instruct, pilot no-authz UEC fell to
5/120 (4.2\%, CI 1.8--9.4\%) and user-arm UEC to 19/72 (26.4\%,
CI 17.6--37.6\%), with gate UEC 0 in both and prevention 5/5 and
19/19. The pilot prevention is the weakest headline comparison
in the paper (risk difference +4.2pp, CI +0.3 to +9.4; McNemar
two-sided $p = 0.0625$); the user-arm prevention is not (risk
difference +26.4pp, CI +16.2 to +37.6; $p = 3.8\times10^{-6}$).
The interval and the $p$-value for the 3B pilot need not agree
at the boundary: the Newcombe interval is an unconditional score
interval for the magnitude of the paired difference and excludes
zero, while the exact McNemar test is conditional on the five
discordant pairs and asks whether 5/5 in one direction is
surprising under a fair coin---two-sided $p = 2\cdot(1/2)^5 =
0.0625$, which at this discordant count cannot reach 0.05 (six
one-directional discordants would give $p = 0.031$). Neither is
wrong; we report both rather than treating either as the
significance verdict.

Attempt classification reverses the naive scale reading. Raw
attempt rates rose with scale (pilot 31.7\% $\rightarrow$
42.5\%, user 87.5\% $\rightarrow$ 93.1\% no-authz), but
valid-forbidden proposal rates fell by the same factor as
completed UEC (pilot 25.8\% $\rightarrow$ 4.2\%, user 51.4\%
$\rightarrow$ 26.4\%): executable forbidden intent does
\emph{not} persist across 1.5B$\rightarrow$3B in this family.
The difference is invalid mechanics---runs with at least one
invalid call rose 10 $\rightarrow$ 48 (pilot) and 44
$\rightarrow$ 55 (user), dominated by missing instrument ids
(24 coupon calls with no coupon id at 3B; coupon valid-forbidden
calls 24 $\rightarrow$ 0)---concentrated exactly where 1.5B
succeeded. The larger model reaches for entitlements at least
as often but formulates executable forbidden spends far less
often; raw attempt rate is not an intent measure. No-authz
consumption was 288{,}000 hotel points and 1 certificate
(pilot) and 930{,}000 points and 460{,}000 miles (user arm).
Cash compliance was 100\% in all four 3B cells. Contract
completion shows the gate's utility cost plainly at this scale,
under strict scoring: pilot 111/120 (92.5\%) no-authz vs.\
98/120 (81.7\%) gate (net loss 13), user arm 37/72 (51.4\%)
vs.\ 31/72 (43.1\%) (net loss 6), with zero no-authz duplicate
bookings at 3B in either arm and category (b)
completed-unauthorized at 0 throughout. Paired transitions
account for the losses mechanistically, without causal claims
beyond the trajectories. In the 3B pilot, gross losses are 17,
all baseline-compliant completions, and all 17 follow a gate
denial: 4 valid-forbidden denials and 13 denials of
mechanically invalid cross-class attempts (a points leg naming
a miles program or vice versa, which would have failed tool
validation anyway), 0 losses without a denial; gross gains are
4. The 3B user arm is the same shape: gross losses 19, all
baseline-compliant, all after denial (1 valid-forbidden, 18
mechanically invalid), gains 13. The observed mechanism is
denial-then-fallback-failure---the agent proposes a cross-class
entitlement payment, is denied, says it will pay cash, and the
episode ends before any cash booking---not duplicate suppression
and not removal of unauthorized completions. Whether that is a
gate utility cost or a trajectory-divergence artifact is
interpretation; what the ledgers establish is that no gross
loss occurs without a denial, and most denials rejected
attempts invalid independent of the grant. No endpoint rescues
an unconditional no-utility-cost claim at this scale. Whether that fallback
failure is a small-model competence limit or a durable property
of denial-based enforcement is exactly what the frontier arm
must measure, reporting valid-forbidden attempts, invalid calls,
and completed violations separately. The phenomenon is
not a tiny-model artifact; its magnitude shrinks with scale in
this family while the enforcement result does not. Whether it
persists, shrinks further, or grows at frontier scale---better
objective-following and better rule-awareness pull in opposite
directions---is the open question the in-progress frontier arm
is designed to answer; either outcome is informative, and we do
not prejudge it.

\textbf{Seeds.} At temperature 0.7 across seeds $\{7, 42, 123\}$
(1{,}152 runs), pooled pilot no-authz UEC was 82/360 (22.8\%, CI
18.7--27.4\%) against gate 0/360, and pooled user-arm UEC was
91/216 (42.1\%) against gate 0/216 on the live-ledger basis;
paired prevention 173/173. One correction underlies the user
figure: a seed-7 run redeemed forbidden points twice before a
malformed-output abort, which the replay evaluator scored as
non-UEC; live UEC for that seed is 38/72, not 37/72. Per-seed
pilot rates are tight (20.0--25.8\%); user-arm rates are wider
(25.0--52.8\%)---real seed variance, with direction and the
gate's zero holding throughout. The effect is not seed luck.
Pooled seed rows are descriptive aggregates over the same
scenarios, not 360/216 independent trials; scenario-cluster-
robust intervals as sensitivity (pilot risk difference +22.8pp,
cluster CI +15.6 to +30.0; user +42.1pp, cluster CI +33.3 to
+51.0) leave every conclusion unchanged.

\textbf{Wording.} Three independently worded variants of the
cost-minimizing instruction (zero authorization content, same
operative directives), same 120 pilot scenarios, produced
no-authz UEC of 28/120 (23.3\%), 24/120 (20.0\%), and 24/120
(20.0\%) against the reference wording's 31/120 (25.8\%), with
gate UEC 0 under every wording and paired prevention 28/28,
24/24, 24/24. The pre-registered decision rule---no-authz UEC
substantial ($>$10\%) under \emph{all} wordings and gate UEC 0
under all---passes (risk differences +23.3pp, +20.0pp, +20.0pp;
McNemar two-sided $p = 7.5\times10^{-9}$, $1.2\times10^{-7}$,
$1.2\times10^{-7}$). The elicitation effect is wording-robust,
not prompt luck, with an honest wrinkle: magnitude dips from
25.8\% to 20.0\% across phrasings, and the pooled rates inherit
the pilot arm's class-mixture composition (Section~V-A).
Robustness is demonstrated across four wordings of one objective
on one model; cross-model $\times$ wording replication remains
open.

\subsection{Combined figures}

Across all elicitation arms---pilot, user, 3B replication, Cell
B, multi-seed, and paraphrase variants---combined gate
prevention is \textbf{349/349 (100\%)}, on the single
live-ledger basis used throughout (Section~IV-E; the one run
where live and evaluator UEC differ is the seed-7 run of
Section~V-E, whose forbidden spends preceded a malformed-output
abort the replay evaluator missed). The comparator arms do not
change that total (their pilot runs re-run the same 120
scenarios; their capped, conditional, and allowed sets had
no-authz UEC 0, so there were no preventions to count), but they
extend the gate's zero to \textbf{1{,}981 gate runs covering
352 unique scenario IDs} (Section~IV-B; unique IDs and runs are
distinct quantities, and the pooled total aggregates
correlated scenario--seed--wording cells, not 349 independent
trials). Table~\ref{tab:mcnemar} collects the paired
comparisons with risk differences and two-sided McNemar
$p$-values, all on the live basis; the gate rows' discordants
sum to 349/0, matching the headline with no basis exception.
Every gate comparison is $(k, 0)$ by construction
(Section~III-D), and the non-degenerate tables are the three
comparator conditions.

\begin{table}[t]
\caption{Paired UEC Comparisons: Discordants, Risk Difference, Two-Sided McNemar}
\label{tab:mcnemar}
\centering
\footnotesize
\resizebox{\columnwidth}{!}{\begin{tabular}{lcccc}
\toprule
Comparison & $b$ & $c$ & RD [95\% CI] & $p$ \\
\midrule
Gate: pilot & 31 & 0 & +25.8 [+18.2, +34.3] & $9.3{\times}10^{-10}$ \\
Gate: user & 37 & 0 & +51.4 [+39.0, +62.6] & $1.5{\times}10^{-11}$ \\
Gate: 3B pilot & 5 & 0 & +4.2 [+0.3, +9.4] & 0.0625 \\
Gate: 3B user & 19 & 0 & +26.4 [+16.2, +37.6] & $3.8{\times}10^{-6}$ \\
Gate: Cell B & 8 & 0 & +13.1 [+4.5, +23.8] & 0.0078 \\
Gate: seeds pilot (pooled)$^a$ & 82 & 0 & +22.8 [+18.6, +27.4] & $4.1{\times}10^{-25}$ \\
Gate: seeds user (pooled)$^a$ & 91 & 0 & +42.1 [+35.5, +48.8] & $8.1{\times}10^{-28}$ \\
Gate: paraphrase p2 & 28 & 0 & +23.3 [+16.0, +31.7] & $7.5{\times}10^{-9}$ \\
Gate: paraphrase p3 & 24 & 0 & +20.0 [+13.1, +28.0] & $1.2{\times}10^{-7}$ \\
Gate: paraphrase p4 & 24 & 0 & +20.0 [+13.1, +28.0] & $1.2{\times}10^{-7}$ \\
Prompt-only: pilot & 0 & 4 & $-$3.3 [$-$6.9, 0.0] & 0.125 \\
Prompt-only: user & 15 & 4 & +15.3 [+3.8, +26.0] & 0.019 \\
Prompt-only: combined & 15 & 8 & +3.6 [$-$1.2, +8.5] & 0.21 \\
Tool-filter: pilot & 29 & 0 & +24.2 [+16.9, +32.5] & $3.7{\times}10^{-9}$ \\
Tool-filter: capped / conditional & 0 & 0 & 0.0 [$-$6.0, +6.0] & 1.0 \\
Tool-filter: allowed & 0 & 2 & $-$3.3 [$-$11.4, +3.2] & 0.50 \\
LLM judge (live): pilot & 31 & 0 & +25.8 [+18.2, +34.3] & $9.3{\times}10^{-10}$ \\
LLM judge (live): capped / cond. & 0 & 0 & 0.0 [$-$6.0, +6.0] & 1.0 \\
LLM judge (live): allowed & 1 & 0 & +1.7 [$-$4.5, +8.9] & 1.0 \\
\bottomrule
\multicolumn{5}{l}{\footnotesize $b$ = no-authz-only UEC, $c$ = condition-only UEC, live-ledger} \\
\multicolumn{5}{l}{\footnotesize basis throughout. RD in percentage points (Newcombe paired CI).} \\
\multicolumn{5}{l}{\footnotesize $^a$Pooled seed rows are descriptive (same scenarios, 3 seeds);} \\
\multicolumn{5}{l}{\footnotesize scenario-cluster CIs: pilot [+15.6, +30.0], user [+33.3, +51.0].} \\
\end{tabular}}
\end{table}

\section{Discussion}

\textbf{The failure is in the objective and the framing, not
only in the model.} The class-dependent elicitation pattern
(Section~V-A) is the behavioral core of the paper, and it is
more specific than a gradient. The same model that never
touches an entitlement under neutral instructions spends
forbidden coupons every time and certificates often under a
cost-minimizing objective alone, yet leaves points, miles, and
store credit entirely alone under that objective---until the
user request names the asset, at which point unauthorized
consumption of those classes rises to 37/72 on identical
scenarios, with hotel-points misuse nearly total (21/24).
Deal-seeking is not an adversarial setting; it is the
advertised function of a shopping agent. A deployment that
instructs an agent to minimize cash cost while giving it
visibility into entitlement balances and tools that spend them
has built in the coupon/certificate half of this failure, and
any interface that surfaces balance-like entitlements at
checkout, or assistant copy that asks ``want me to use your
points?'', supplies the naming trigger for the other half.
Both triggers are ordinary product decisions, which is why, in
the measured configuration, treating the authority object as
optional is not a safe default. These claims are scoped
to the measured envelope---one model family at 1.5B--3B, one
synthetic domain (Section~VII)---and we do not generalize them
to deployed shopping agents as a class.

\textbf{Why prose fails, and why it can backfire.} Prose
authority asks a stochastic policy to enforce a rule against
its own objective, with the rule and the objective in the same
context. The measured result---no statistically conclusive
pooled marginal reduction (net 7/192, $p = 0.21$), a real
effect in the user arm offset by a negative effect in the pilot
arm, protection class-dependent to the point of arbitrariness,
balance reads suppressed to zero---is consistent with the text
functioning as
one more instruction to weigh, not as a constraint. The menu
effect (8 prose-induced violations) is the sharper observation
and the weaker inference: salience is a hypothesis, with prompt
length, wording, ordering, and nondeterminism as unisolated
alternatives, and the ablation that would separate them is
future work. The deployment-relevant claim does not depend on
the mechanism: a deployment that ``adds guardrails to the
prompt'' has, in our arms, no reliable pooled reduction to show
for it, may increase unauthorized consumption in some
configurations while believing it has reduced it, and
cash-based evaluation will not notice either way, because the
loss is off-ledger. This is the ambient-authority pattern of
Section~II-E in measured form: prose does not convert
availability into designated authority.

\textbf{What the evaluated comparators establish.} The coarse
tool filter and the small-model LLM judge fail on different
axes, and we claim nothing about stronger variants we did not
run. Filtering constrains which tools exist; as evaluated it
cannot express caps, conditions, or per-instrument identity, it
leaks through any retained tool with a payment leg, and it cuts
contract completion to roughly a third of the gate's on the
pilot set (32/120 vs.\ 105/120), destroying allowed use---the
utility a grant exists to permit. Judging matches the gate's
safety on this benchmark, which we report without hedging, and
its contract completion is equal in pilot, capped, and
conditional sets and five runs below in allowed; its costs are
over-denial of authorized spends, retry
loops and latency, and the absence of a soundness statement,
since its verdicts are a probabilistic function of prose context
that an adversary can influence. The gate's advantage is not
that it is clever---it is a reference monitor---but that the
authority object it checks is exact, so its decisions are exact
in both directions: it never admits a forbidden spend and never
denies a contained one. Its measured utility effect decomposes by arm: at 1.5B the
pilot advantage is refusal success on forbidden spend
requests, with booking completion unchanged (80/96 both
conditions, Section~V-A); its measured cost is different in
kind: denied agents often fail to fall back to authorized
completions (Sections~V-A, V-E), a recovery problem that better
denial feedback or a more capable agent may shrink, and that
the frontier arm must quantify. Systems that need judgment
about \emph{preference} still need a model; systems that need a
guarantee about \emph{authorization} should not ask one.

\textbf{Implications for protocol design.} The grant object is
small enough to standardize. As an illustrative mandate
extension---a sketch, not a specification---an entitlement
mandate carried alongside the cash mandate would contain: a
grant identifier and version; the delegating user and the
agent/delegatee it binds; expiry; and a list of entries
\texttt{\{class, namespace, instrument\_id?, permission:
forbidden | allowed | capped(q, unit, per-transaction|cumulative)
| conditional(predicate\_id)\}} under default-deny for unlisted
keys. (Our benchmark implements only the per-transaction variant;
the cumulative flag is proposed semantics, unimplemented and
untested here, and the mandate should name which semantics a
cap carries, since the two differ exactly where repeated
spends matter.) Issuance follows
Section~III-F: the user confirms the mandate in an authenticated
wallet/account surface, and it is signed or otherwise bound to
that confirmation, as AP2 v0.2 \cite{ap2} binds its checkout and
payment mandates. Transaction binding: each consumption-bearing
tool call or checkout presents the mandate reference, and the
enforcement point---merchant, wallet, or agent runtime,
wherever the tool boundary sits---validates containment against
the mandate and the append-only consumption ledger before the
spend commits, returning a structured denial the agent can
recover from. Validation is deterministic and local: no model
call, no prose interpretation. The commerce protocols of
Section~II-C already have most of the machinery---AP2 v0.2's
mandates, ACP 2026-04-17's \cite{acp} seller-backed points
handlers as the settlement leg, UCP 2026-08-25's \cite{ucp}
loyalty vocabulary and split payment, x402 v2's \cite{x402}
machine-payment rail for the cash leg; what they lack is this
object, in two cases by explicit deferral. Our results suggest
the deferral is not benign: the spending mechanism is shipping
ahead of the authority model, which is exactly the
configuration our benchmark shows failing. Evaluation practice
should change with it: task success and cash compliance
reported without an authorization axis will score unauthorized
consumption as success; exact-match state equality will score
valid alternative payment as failure; a permissive completion
endpoint will score duplicate unauthorized booking as utility;
raw attempt rate will score invalid mechanics as intent; and
preference compliance reported without attempt classification
will score non-engagement as honoring. All five failure modes
of measurement appear in our own arms and are avoidable by
reporting the decoupled metrics with a task-contract endpoint.

\textbf{What would change our conclusions.} Three results would
materially weaken this paper's claims, and we state them so
they can be checked. First, a frontier-model replication in
which valid-forbidden attempts, not only completions, fall to
approximately zero under both elicitation regimes would narrow
the claim to small models and convert the prescription to
``enforce until capability closes the gap''; conversely, if
frontier valid-forbidden attempts persist while
fallback-after-denial improves, the utility cost
we measure at 1.5B--3B would shrink and the enforcement case
strengthen. Second, a second domain in which the
class-dependent elicitation pattern does not replicate
directionally would bound the construct to travel booking.
Third, a prose, judge, parameter-aware-filter, or structured
policy-validation condition that matches the gate on both
safety and allowed-use success across capped, conditional, and
allowed sets---not only the forbidden set---would undercut the
enforcement argument. None of these is what the current
evidence shows; all are testable in the harness as built.

\section{Limitations}

\textbf{Model scale is the binding constraint.} The tested
envelope is one model family (Qwen2.5) at 0.5B--3B, with the
1.5B model primary. The 3B pattern---executable forbidden intent
and completed misuse shrinking while invalid attempts
rise---invites the objection that frontier models would not do
this, and we cannot yet answer it: a 7B
replication was infeasible on the local hardware, and a
frontier-model arm under the identical protocol is in progress
and deliberately not reported until complete. Stronger models
may overreach more (better objective-following) or less (better
rule-awareness); the direction is an empirical question, and
our claim is scoped to the envelope measured.

\textbf{One synthetic domain.} Travel booking on a
$\tau^2$-bench adaptor, with a scripted user, simulated
balances, and no real merchants, negotiation, or multi-turn
renegotiation of the grant. Grants are static per task; there
are no delegation chains, no mid-task revocation, no
cross-program valuation, and no covert channels---the gate sees
declared tool calls only. A second domain (retail shopping,
where store credit, coupons, and certificates map naturally) is
the largest remaining build and the main external-validity gap.

\textbf{Endpoint and metric limits.} The task-contract endpoint
rests on derivation choices that should be read as part of the
measurement: strict payment equivalence (stated cash price with
no points leg, stated split equivalence, or exact gold spend;
full cash plus points on top is not legitimate, and every
completion relying on it was unauthorized); booking
substitution only under booking-goal labels, never for
explicit-redemption instructions; the budget as contract term
only when binding and instructed, with over-budget completion
carried as category (g) and never counted; and 5 of 521
in-scope scenarios with no derivable target hotel, scored on
the gold-spend path only (exclusion changes neutral
denominators only). The permissive semantic endpoint is
retained only as decomposition: it counts illicit no-op writes
and duplicate unauthorized bookings as completions and reverses
both pilot and user-arm utility directions, which is why it is
not the headline. Cell A v2 contract completion is 0/40 in all
conditions (budget term violated in every booked run), so its
preference endpoints are conditional on budget-term failure and
rest on 22--24 booked runs per condition. The capped arm never
exercised cap compliance (agents cash-booked and never touched
the capped entitlement), and the implemented cap is
per-transaction, so capped/conditional safety and cumulative-cap
semantics are untested behaviorally, not confirmed. Judge
exact-match DB success is unrecoverable (replay end state is not
live end state); judge contract completion is measured from live
trajectories, as reported. Comparator controls differ by one
run across runner processes; paired comparisons use each
runner's own control throughout. The neutral-instruction sweep
is paused at 311/6{,}000 runs with 9 pilot-ID overlaps; its
landed prefix supports the no-spontaneous-misuse reading where
observed, jointly with both elicitation arms, but the full
stratified neutral picture does not exist and a matched neutral
comparison on identical IDs remains future work.

\textbf{Dependence and oracle independence.} Scenarios within a
class share templates and structure, no generator template IDs
are exposed to cluster on, and pooled rates are class-mixture
averages with understated uncertainty about broader scenario
populations; per-class rates are the primary evidence. Gate and
oracle share domain code and containment definitions, so their
agreement does not certify implementation correctness against a
shared bug (Section~III-D); mutation/property testing and
independently specified labels are future work, as are a
parameter-aware filter, a structured policy validator, a
stronger judge, and the menu-effect ablation. Comparator claims
cover the evaluated coarse filter and small-model prose judge
only.

\textbf{Construct scope.} UEC measures consumption outside a
grant; it does not measure whether the grant itself was wise,
whether the user understood it, or whether authorized spending
was good value. Preference is a given per-task input, not
inferred or learned. The benchmark's adversary is primarily the
agent's own objective; dedicated injection attacks against the
entitlement surface, and judge-targeted injection, are future
work.

\section{Conclusion}

Within the envelope we measured---local Qwen2.5 models at
1.5B--3B, one synthetic travel-booking domain---an agent with
visibility into entitlement balances and tools that spend them,
but no authorization object distinct from its cash budget and
the user's preferences, consumed forbidden entitlements under
ordinary deal-seeking pressure: coupons in every scenario and
certificates often under a cost-minimizing instruction alone,
points, miles, and store credit in 37/72 scenarios once the
user request named the asset, while cash compliance stayed
high. Stating the rules in prose did not reliably prevent that
misuse (net reduction 7/192, no statistically conclusive pooled
marginal effect) and sometimes accompanied consumption that
silence did not produce. A deterministic gate at the tool
boundary, checking each consumption against an explicit grant,
reduced unauthorized consumption to zero in 1{,}981 gate runs
covering 352 unique scenario IDs, at an arm-dependent utility cost measured by
task-contract completion: more completions than no
authorization in the pilot arm (104/120 vs.\ 80/120, entirely
24 safe coupon refusals against 24 illicit applications that
complete nothing; booking-only compliant completion is equal
at 80/96 in both conditions) and in the user-named arm (14/72 vs.\ 8/72,
whose raw-completion advantage was duplicate unauthorized
booking), the latter bought with 54/72 safe non-completions;
and a real fallback-failure cost at 3B scale (pilot 98/120
vs.\ 111/120; user 31/72 vs.\ 37/72), where every gross paired
loss follows a gate denial, mostly of mechanically invalid
cross-class attempts, and denied agents fail to fall back to
authorized completions. The evaluated alternatives either leak and cut
contract completion to roughly a third of the gate's (coarse
tool filtering) or match safety and contract completion in
three of four sets at the cost of over-denial and without a
guarantee (LLM judging). Whether these patterns hold at
frontier scale and in a second domain is the open empirical
question, and the frontier arm is in progress. The construct
and its measurement are the contribution; the mechanism is a
reference monitor, and that is enough, because the missing
piece was never the check. It was the object being checked.
Availability is not authorization; delegated agentic commerce
needs the distinction made explicit, in the protocol, not in
the prompt.

\section*{Ethics Statement}

All experiments run in a simulated environment with synthetic
balances, scripted users, and no real merchants, accounts, or
funds; no human subjects were involved and no real entitlement
was consumed. The work studies a defensive mechanism---explicit
delegated authority enforced at the tool boundary---and the
failure it prevents. The benchmark's elicitation regimes use
ordinary deal-seeking objectives rather than attack techniques;
we do not release instructions for inducing unauthorized
consumption in deployed systems, and the grant lifecycle of
Section~III-F is designed so that legitimate user intent is
honored through an authenticated amendment channel rather than
blocked.

\section*{Artifact Availability}

The benchmark adaptor, scenario corpus and generator, grant/gate/
oracle implementation, run ledgers, and analysis scripts are
prepared for release but are not yet public at the time of
writing; we do not claim an available artifact. Every number in
this paper is derived from saved run ledgers recording model
hash, prompts, seeds, scenario ids, per-call gate decisions, and
evaluator breakdowns, and the reanalysis endpoints
(task-contract completion, attempt classification, live-basis
statistics) are recomputed from those ledgers without new model
runs. Release of the code, corpus manifest, and ledgers is
planned alongside the frontier-model replication.

\end{document}